\documentclass{aa}

\renewcommand{\linenumbers}{}
\renewcommand{\runninglinenumbers}{}

\renewcommand{\runningpagewiselinenumbers}{}

\usepackage[dvipsnames]{xcolor}
\usepackage{physics}
\usepackage{bm}
\usepackage{orcidlink}
\usepackage{float}
\usepackage[table]{xcolor}
\newcommand\gaia{\textit{Gaia}}

\usepackage{orcidlink}
\definecolor{criterionPink}{HTML}{FBE4EC}
\usepackage{graphicx}
\usepackage{txfonts}
\usepackage{hyperref}
\hypersetup{
  colorlinks   = true, 
  urlcolor     = blue, 
  linkcolor    = blue, 
  citecolor   = blue 
}
\newcommand{\ari}{Zentrum f{\"u}r Astronomie der Universit{\"a}t Heidelberg, Astronomisches Rechen-Institut, M{\"o}nchhofstr. 12-14, 69120 Heidelberg, \\ Germany}
\newcommand{\oauw}{Astronomical Observatory, University of Warsaw, Al. Ujazdowskie 4, 00-478 Warsaw, Poland}
\newcommand{\ncbj}{Astrophysics Division, National Centre for Nuclear Research, Pasteura 7, 02-093 Warsaw, Poland}
\newcommand{\athens}{National Observatory of Athens, IAASARS, 
Ioannou Metaxa and Vasileos Pavlou GR-15236 Athens, Greece}
\newcommand{\lco}{Las Cumbres Observatory, 6740 Cortona Drive, Suite 102, 93117 Goleta, CA, USA}
\newcommand{\carnegie}{The McWilliams Center for Cosmology \& Astrophysics, Department of Physics, Carnegie Mellon University, Pittsburgh, PA 15213, USA}
\newcommand{\weizmann}{Department of Particle Physics and Astrophysics, Weizmann Institute of Science, Rehovot 76100, Israel}

\begin{document} 

\title{Microlensing black holes from Gaia Data Release 4}
    \titlerunning{Microlensing black holes from Gaia DR4}
    \author{Zofia Kaczmarek\orcidlink{0009-0007-4089-5012}\inst{1}
    \and
    Łukasz Wyrzykowski\orcidlink{0000-0002-9658-6151}\inst{2,3,4}
    \and
    Mauritz Wicker\orcidlink{0009-0006-7642-0943}\inst{2}
    \and
    Katarzyna Kruszy\'{n}ska\orcidlink{0000-0002-2729-5369}\inst{5,6}
    \and
    Krzysztof~A.~Rybicki\orcidlink{0000-0002-9326-9329}\inst{2,7}
    }

    \institute{
    \ari
    \and
    \oauw
    \and
    \ncbj
    \and
    \athens
    \and
    \lco
    \and
    \carnegie
    \and
    \weizmann
    }

   \date{Received XXX}

 
  \abstract
   {\gaia~Data Release 4 (DR4) has provided a rich dataset of time-resolved photometric and astrometric measurements. }
   {We revisit the 28 microlensing events designated as dark remnant (neutron star or black hole) lens candidates in the \gaia~DR4 microlensing catalogue with an in-depth analysis.} 
   {We perform joint fits to time-series photometric and astrometric data from \gaia~DR4. Equipped with the full DR4 catalogue, we analyse possible alternative explanations for observed signals, such as intrinsic variability, blending, and crowding effects.}
   {We find that \textit{Izanamisia}, the lens of the GaiaDR4-ULENS-0826 event, is a black hole with a mass of $5.44^{+0.82}_{-0.70} M_\odot$. After the black hole OB110462, this is the second unambiguous discovery and mass measurement of an isolated dark stellar remnant. We also report on three strong black hole candidates (`silver sample') with median inferred masses of $8.5-13.1 M_\odot$ and significant astrometric microlensing signal. Four further candidates constitute the `bronze sample'; they have inferred masses consistent with black hole or neutron star lenses ($1.9-4.9 M_\odot$) and significant astrometric signal, although the lower quality of their available data warrants a careful analysis accounting for potential contamination. We discuss the lenses in detail and propose how their mass constraints can be tightened with follow-up observations as well as incorporating archival data.}
   {}


   \maketitle

\section{Introduction}
\label{sec:introduction}

    Gravitational microlensing \citep{Paczynski1986, Paczynski1996} occurs when the gravitational field of a foreground object (the lens) deflects and magnifies light from a background source. Since gravitational deflection depends on the lens mass \citep{Einstein1916} and does not require the lens to emit light, microlensing provides a powerful technique for studying inherently dark objects: for example, wide-orbit \citep[e.g.,][]{Beaulieu2006, Suzuki2016} and free-floating planets \citep[e.g.,][]{Mroz2020, SanAndresNavarro2026}, brown dwarfs \citep[e.g.,][]{Ranc2015, Han2024}, and even the speculated exo-moons \citep{Liebig2010, Lastovka2025}.
    
In particular, gravitational microlensing is the only technique capable of discovering dark, isolated stellar remnants, such as black holes or neutron stars. This is especially valuable, as all other channels of black hole discovery rely on binary systems (e.g., X-ray binaries -- \citealt{McClintock1986, Corral2016}, astrometric wide binaries -- \citealt{GaiaBH2, GaiaBH1, GaiaBH3}, gravitational wave mergers -- \citealt{LIGO2025, LIGO2026}).  Similarly, isolated neutron stars can only be discovered if they are pulsars \citep[e.g.,][]{Manchester2005} -- a brief phase in their lifetime \citep{Popov2006}; neutron star mass measurements have so far only been available for binary systems \citep[e.g.,][]{Kramer2006, Weisberg2010, Rawls2011}. With gravitational microlensing discoveries, we can establish an unbiased sample of stellar remnants, shedding light on the many open problems regarding their population: natal kicks \citep[e.g.,][]{Gunn1970, Hobbs2005, Igoshev2021, ODoherty2023, Popov2025}, initial--final mass relations \citep[e.g.,][]{Raithel2018, Rose2022}, formation channels and evolutionary tracks \citep[e.g.,][]{Olejak2020, Burrows2025}, or the debated existence of a mass gap between neutron stars and black holes \citep[e.g.,][]{Bailyn1998, Fryer2012, Kreidberg2012, WyrzykowskiMandel2020, ElBadry2024}.
    
To date, only one isolated black hole has been known \citep{Sahu2022, Lam2022}; with its exception, mass measurements for Galactic black holes came from binaries including a black hole and a stellar companion. This is in stark contrast with the estimates of the total population: our Galaxy is expected to host approximately $10^8$ stellar-mass black holes \citep{Timmes1996, Samland1998, AgKa2002, Olejak2020, Sweeney2022, Wagg2026}; moreover, about 90\% of them are expected to be isolated \citep{Renzo2019, Olejak2020, Kochanek2021}; most of those in multiple systems are paired with another black hole, and only $\approx0.3$\% of Galactic black holes have a non-compact companion \citep{Olejak2020}.

The reason for this scarcity is the difficulty of lens mass measurement, which requires astrometry at a milli- or submilliarcsecond precision, only available at several most advanced observing facilities. Follow-up at those facilities is expensive, difficult to obtain, and can only be performed for a handful of best candidates selected from samples of $\sim10^4$ events \citep[e.g.,][]{Kaczmarek2025}. To date, follow-up observations for black hole candidates have been conducted at the Keck Observatory \citep{Lu2016, Huston2026} and the \textit{Hubble Space Telescope} \citep{Sahu2022, Lam2022b, Lam2022}. These observations yielded one black hole discovery -- of the $7 M_\odot$ isolated black hole in the event OGLE-BLG-2011-0462, hereafter OB110462 \citep{Sahu2022, Lam2022, Mroz2022}. Precise mass measurements have also been obtained for several predicted events with luminous lenses, including known white dwarfs \citep{Sahu2017, McGill2023} and Proxima Centauri \citep{Zurlo2018}.

This observational landscape is being transformed by ESA's cornerstone space mission, \gaia\ \citep{thegaiamission}, which has been revolutionising astrometry and unlocking new ways of exploring our Galaxy. During the 10.5 years (July 2014 -- January 2025) of its science operations, \gaia~conducted routine astrometry measurements at a milliarcsecond precision. These epoch measurements have just been released to the public for the first time in the long-awaited \gaia~Data Release 4 \citep[DR4;][]{GaiaDR4main}. DR4 includes epoch photometry, astrometry and spectroscopy data products for its 2 billion stars, collected over the first 5.5 years of \gaia 's science operations. This Data Release also includes a microlensing event catalogue  \citep{GaiaDR4lensing}, which for the first time includes the use of astrometric time-series data to estimate lens masses and distances.
    
Indications of astrometric signal had been seen in \gaia 's microlensing events (Gaia16aye\footnote{\url{https://www.cosmos.esa.int/web/gaia/iow_20210924}} -- \citealt{Wyrzykowski2020}, Gaia-DR3-ULENS-001 -- \citealt{Jablonska2022}) already before DR4. Long before the launch of \gaia , \citet{BelokurovEvans2002} recognised its great promise for astrometric microlensing. More recently, \citet{Rybicki2018} assessed the prospects for black hole mass measurements with \gaia , incorporating realistic post-launch cadence and precision models, in a case study of a black hole lens candidate from the OGLE survey \citep[][]{OGLEIV}. In preparation for DR4, \citet{Kaczmarek2026} created a realistic all-sky mock catalogue of microlensing events as observed by \gaia\ and analysed the accuracy of their classification and mass measurements. All of the studies outlined above highlight the unique capabilities of \gaia\ and support the feasibility of modelling astrometric microlensing signal found in the mission's time-series data.
    
    However, there are known effects (crowding, blending) that decrease the quality of \gaia 's epoch astrometry and may make parameter inference challenging \citep{Fabricius2021, GaiaverseV, Luna2023, Holl2023, CastroGinard2024}. These issues disproportionately affect crowded fields, e.g. those located in the Galactic bulge, which is also where most lensing events are found. In the official \gaia~DR4 microlensing pipeline \citep{GaiaDR4lensing}, possibilities for detailed analysis were also limited; the pipeline prioritised speed, predictable behaviour, and robustness for large-scale automated processing. The limitations, parameter sensitivity, and recovery efficiency of this pipeline are described in detail by \citet{Pucek2026}.
    
    In this work, we analyse in detail the 28 dark remnant lens candidates from the DR4 catalogue. In particular, we apply strict filtering routines to \gaia~data to account for the impact of effects like stray light, source confusion, blending or intrinsic stellar variability. We then model the dark lens candidate events with a nested sampling code that performs a joint fit to photometry and astrometry. We infer lens masses and discuss their nature. We find a high-confidence black hole \textit{Izanamisia}\footnote{Dark lens candidate names in the \gaia\ DR4 microlensing catalogue are based on underworld mythologies from around the world with the added suffix {`-sia'/`-ia'}. See \citet{GaiaDR4lensing} and \href{https://gea.esac.esa.int/archive/documentation/GDR4/Data_analysis/chap_cu7var/sec_cu7var_ml/}{Gaia DR4 Documentation: Microlensing} for more details.}, for which we provide a precise mass measurement of $5.44^{+0.82}_{-0.70} M_\odot$. We also list three more `silver-sample' plausible black hole candidates that have inferred masses of 8.5 --13.1 $M_\odot$ but less stringent parameter constraints, and four `bronze-sample' candidates that may be black holes or neutron stars, but require an in-depth analysis in light of possible data contamination by flux from neighbouring stars.
    
    The paper is structured as follows. In Section~\ref{sec:data}, we describe the \gaia\ datasets used in this work, data processing and filtering procedures. In Section~\ref{sec:methods}, we cover the models of photometric and astrometric microlensing, and our fits of those models to the data. In Section~\ref{sec:candidates}, we present our results, including a comprehensive discussion of best candidates. We infer the physical properties of the lenses and examine the evidence for their dark remnant nature. Finally, in Section~\ref{sec:discussion}, we discuss and summarise our findings.

\section{Data}
\label{sec:data}

\subsection{Epoch photometry and astrometry}

We queried the \gaia\ DR4 catalogue to recover epoch photometry \citep{GaiaDR4phot} and epoch astrometry \citep{Hernandez2026} for the 28 dark remnant lens candidates selected by \citet{GaiaDR4lensing}.

For epoch astrometry, we did not adopt the \texttt{used\_by\_agis\_al} criterion, as AGIS (Astrometric Global Iterative Solution; the main \gaia\ astrometric pipeline) cuts off outliers from the 5-parameter solution \citep{Lindegren2012}. For lenses with particularly large astrometric microlensing shifts, this could potentially remove epochs with strong signal. Instead, we need to recover the astrometric quality cuts with per-CCD cleaning. We reject all CCDs where \texttt{ccd\_proc\_flags} gives any fit result (from bits 0-3) other than 0 (\texttt{Success}), 4 or 9. According to the \gaia\ DR4 data model\footnote{\url{https://www.cosmos.esa.int/web/gaia/dr4-prerelease}}, results may still be reliable for codes 4 (\texttt{MaximumIterationExceeded}) or 9 (\texttt{Odd LSF/PSF Success}). 
Similarly to AGIS, we drop all measurements from the SkyMapper CCD. We also reject CCDs where bits 5 (result is not available) or 10 (all the samples in this window were discarded on board) are set in \texttt{ccd\_proc\_flags}, as well as those with non-finite or missing \texttt{centroid\_pos\_al}. We reject whole transits with \texttt{transit\_proc\_flags} bit 15 (attitude issues), bias strategy result from  \texttt{transit\_proc\_flags} (bits 4-6) equal to 0 (`UNDEFINED/FAILURE'), missing barycentric correction \texttt{obs\_time\_bary\_corr}, and another source in the window (\texttt{multipeak} or \texttt{blended} set to \texttt{True}).

After this pre-cleaning process, instead of removing outliers based on the reported per-CCD error, we use sigma-clipping (at 5$\sigma$) of the AGIS 5-parameter fit residuals. With this strategy, single extreme outliers are still removed; however, if a source has increased scatter in residuals of the 5-parameter solution, e.g. due to additional astrometric microlensing signal, cuts are more relaxed and allow for retaining the signal. Therefore, we have achieved a data-cleaning strategy similar to that of AGIS, but still allowing epochs with strong light deflection to contribute to the solution. The remaining CCDs are averaged within one FoV transit with inverse-variance weights.

\begin{figure}
	\includegraphics[width=\columnwidth]{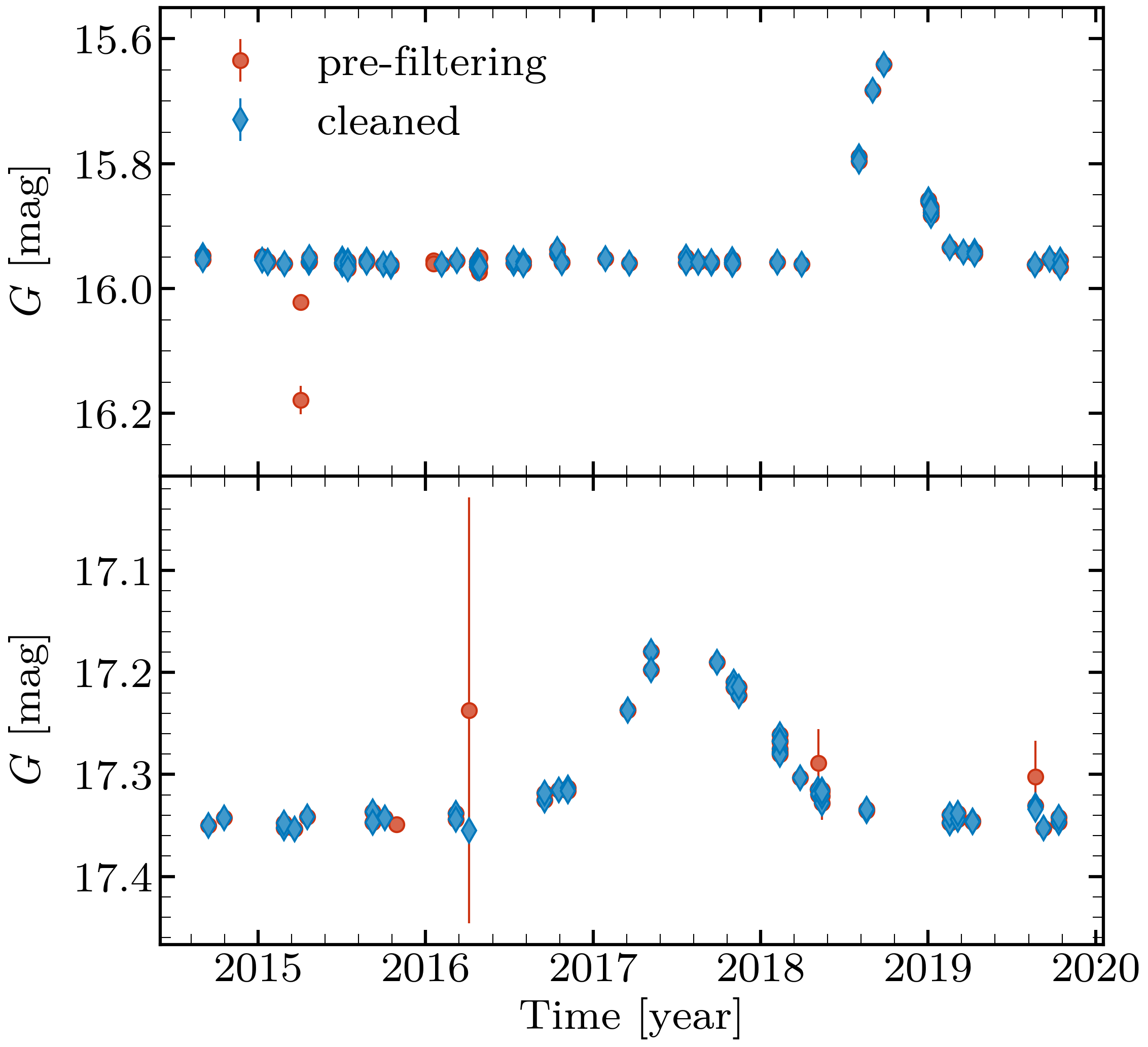}
    \caption{Example lightcurves for events from the candidate sample before and after the epoch photometry filtering.}
    \label{fig:cleaned_LC}
\end{figure}

For epoch photometry, we found that observations flagged as contaminated in astrometry (e.g., multipeak or blended) often also produced $G$ photometry inconsistent with the event (e.g., significantly fainter than the baseline). Therefore, we use the same grid of epochs $\times$ CCDs as for astrometry, and likewise average within one FoV transit with inverse-variance weights. In Figure~\ref{fig:cleaned_LC} we show the improvement of photometric data quality after this astrometry-based filtering process. We only use $G$-band photometry -- we discuss in Section~\ref{sec:add_data} that BP/RP data is highly impacted by noise, especially in dense fields.

\subsection{Additional data}
\label{sec:add_data}

Beyond the astrometric and photometric time-series data used in modelling, we use auxiliary datasets to assess the reliability of \gaia 's measurements. In particular, we use Image Parameter Determination \citep[IPD;][]{Fabricius2016, Hernandez2026} data to flag sources in our sample that may have significant contamination of astrometric data. We also flag solutions from the secondary-source pipeline (SEAPipe, \citealt{Harrison2023, Harrison2026}) where the reported `winning' source IDs for photometric and astrometric data differ. We describe all conditions for the flag in Table~\ref{tab:flags}. Microlensing typically occurs in crowded fields, which are disproportionally affected by contamination in astrometry \citep[e.g.,][]{Luna2023}; almost a third (29\%) of our events trigger at least one of the conditions. We deliberately include flagged events in our modelling to gain insight into whether their parameters can also be reliably constrained; in principle, epoch data could be successfully cleaned (e.g., by removing blended and multi-peaked transits) and provide correct solutions even for such events.

\begin{table*}
\begin{center}
\renewcommand{\arraystretch}{1.3}
\caption{Conditions for our flag indicating likely contamination of astrometric data.}
\label{tab:flags}
\begin{tabular}{p{8.8 cm} p{0.2 cm} p{8.3 cm}}
\hline \hline
Condition & & Issue addressed \\
\hline
\texttt{ipd\_gof\_harmonic\_amplitude} > 0.1 & & non-isotropic spatial structure$^{1,2}$\\
\texttt{ipd\_frac\_multi\_peak} > 2 & & more than one peak within single windows$^{2}$ \\
\texttt{ipd\_frac\_high\_gof} > 10 & & unsuccessful fits to a single point source PSF/LSF\\
\texttt{ipd\_frac\_odd\_win} > 10 & & odd-window transits, e.g., truncation due to nearby source\\
\texttt{astrometry\_origin} = \texttt{gaia\_source\_environment} AND \texttt{winning\_source\_id\_astro} $\neq$ \texttt{winning\_source\_id\_phot} & & astrometry from SEAPipe: the source that provided the astrometry is not the source that provided the photometry \\

\hline
\end{tabular}
\tablefoot{All sources flagged for any other IPD condition were also flagged for high \texttt{ipd\_gof\_harmonic\_amplitude}. Recommended quality cuts adapted from: $^1$\citet{Fabricius2021}, $^2$\citet{Halbwachs2023}.}
\end{center}

\end{table*}

The IPD statistics capture structure on scales down to $\sim150$ mas \citep{Mannucci2023, Zanchettin2023} and are limited by the pixel size of 59 mas. Even in the most crowded fields, \gaia 's source density peaks at $1.4 \times 10^6$ sources per square degree \citep{CantatGaudin2023} -- corresponding to a nearest neighbour distance of 1.5'', or a <1\% chance of a neighbour nearer than <0.15'' (assuming a random Poisson 2D distribution). Therefore, we assume that analysing IPD statistics combined with testing the hypothesis of extra light from the luminous lens (see Section~\ref{sec:fits}) should sufficiently cover possible scenarios of data contamination.

We have also attempted using epoch BP/RP data \citep{GaiaDR4XP} as an extra filter to exclude contamination by neighbours. However, due to the large (3.5 $\times$ 2.1'') size of their windows, the Blue and Red Photometers are significantly more vulnerable to contamination by neighbours several arcseconds away than $G$ photometry and astrometry; they also are more impacted by noise (e.g., collecting more sky background). We found that BP/RP spectra are not effective in filtering for contaminated $G$ data, and filters alerting to any BP/RP contamination are overly strict. Therefore, we only use this data product on an individual-event basis when analysing the best candidates (in Section \ref{sec:candidates}).

\section{Methods}
\label{sec:methods}

\subsection{Photometric and astrometric microlensing models}

The characteristic angular scale of a gravitational microlensing event is
the angular Einstein radius,
\begin{equation}
    \theta_{\rm E} =
    \sqrt{\frac{4GM_L}{c^2}
    \left(\frac{1}{D_L}-\frac{1}{D_S}\right)},
    \label{eq:thetaE}
\end{equation}
where $M_L$ is the lens mass, and $D_L$ and $D_S$ are
the distances to the lens and source, respectively. In the standard
point-source, point-lens (PSPL) model, $\theta_{\rm E}$ cannot be
measured from photometry alone. Instead, the light curve
constrains the event timescale (Einstein time):
\begin{equation}
    t_{\rm E} = \frac{\theta_{\rm E}}{\mu_{\rm rel}},
\end{equation}
where $\mu_{\rm rel}$ is the relative lens--source proper motion. If
the effects of the observer's orbital motion are detectable, the
light curve can also constrain the microlensing parallax:
\begin{equation}
    \pi_{\rm E} =
    \frac{a_\oplus}{\theta_{\rm E}}
    \left(\frac{1}{D_L}-\frac{1}{D_S}\right),
    \label{eq:piE}
\end{equation}
where $a_\oplus=1\,\mathrm{AU}$. As the parallax effect provides information about the direction of relative motion (i.e., its orientation with respect to the projected orbit), microlensing parallax is usually represented as a vector $\boldsymbol{\pi}_{\rm E}$ with magnitude $\pi_{\rm E}$ and the direction of $\mu_{\rm rel}$. The relative source position with
respect to the lens, $\boldsymbol{u}(t)$, expressed in units of
$\theta_{\rm E}$, combines rectilinear lens--source motion with the parallax component. As the separation
$u=|\boldsymbol{u}|$ changes with time, the photometric magnification
and the corresponding magnitude variation are given by
\begin{equation}
    A(u) = \frac{u^2+2}{u\sqrt{u^2+4}},
    \qquad
    \Delta m = -2.5\log_{10}A(u).
    \label{eq:ampl}
\end{equation}
The displacement of the unresolved image centroid relative to the
unlensed source position, also expressed in units of
$\theta_{\rm E}$, is
\begin{equation}
    \Delta\boldsymbol{u} =
    \frac{\boldsymbol{u}}{u^2+2}.
    \label{eq:displacement}
\end{equation}

Under the assumption that all observed light originates from the
source, the PSPL light curve is described by six parameters:
$t_0$, $u_0$, $t_{\rm E}$, the two components of
$\boldsymbol{\pi}_{\rm E}$ (or, equivalently, its magnitude and
direction), and the baseline magnitude $m_0$. The unlensed
astrometric trajectory of the source is described by the standard
five-parameter astrometric solution ($\alpha_0$, $\delta_0$, $\mu_{\alpha*}$, $\mu_\delta$, $\varpi$). The astrometric microlensing effect adds the displacement $\Delta\boldsymbol{u}$ scaled by $\theta_{\rm E}$, the final parameter. The joint photometric
and astrometric model therefore has 12 parameters.

If the lens contributes extra light, an extra parameter for fractional flux contributions is added:
\begin{equation}
    f_{s} = \frac{F_{S}}{F_{S}+F_{L}},
\end{equation}
where $F_{S}$ is the flux from the source and $F_{L}$ from the lens. Eqs. (\ref{eq:ampl}) and (\ref{eq:displacement}) then become more complex; the photometric variation is:
\begin{equation}
    \Delta m = -2.5\log_{10}
    \left[f_sA(u)+1-f_s\right].
    \label{eq:ampl_blend}
\end{equation}
The astrometric displacement relative to the unlensed, flux-weighted
source--lens centroid, in units of $\theta_{\rm E}$, is
\begin{equation}
    \Delta\boldsymbol{u} =
    \left[
    \frac{f_sA(u)}{f_sA(u)+1-f_s}
    \left(1+\frac{1}{u^2+2}\right)
    -f_s
    \right]\boldsymbol{u}.
    \label{eq:displacement_blend}
\end{equation}

Extra flux can also come from unrelated close neighbours, further complicating the astrometric track. In photometry alone, flux contribution from the lens and unrelated neighbours cannot be distinguished.

A joint measurement of $\theta_{\rm E}$ and $\pi_{\rm E}$ allows
the lens mass to be determined as
\begin{equation}
    M_L = \frac{\theta_{\rm E}}{\kappa\pi_{\rm E}},
    \qquad
    \kappa \equiv \frac{4G}{c^2a_\oplus}
    \simeq 8.144\,\frac{\mathrm{mas}}{M_\odot}.
    \label{eq:lens_mass}
\end{equation}
The source and lens distances follow from the source parallax
$\varpi_{S}$ and the relative parallax
$\pi_{\rm rel}=\theta_{\rm E}\pi_{\rm E}$:
\begin{equation}
    \frac{D_S}{\mathrm{kpc}}
    = \left(\frac{\varpi_{S}}{\mathrm{mas}}\right)^{-1},
    \qquad
    \frac{D_L}{\mathrm{kpc}}
    = \left(
    \frac{\varpi_{\rm S}+\theta_{\rm E}\pi_{\rm E}}
         {\mathrm{mas}}
    \right)^{-1}.
\end{equation}
Finally, knowing its distance, we can also calculate the transverse velocity of the lens:
\begin{equation}
    \boldsymbol{\mu}_{L}
    = \boldsymbol{\mu}_{S}
    + \frac{\theta_{\rm E}}{t_{\rm E}}
      \frac{\boldsymbol{\pi}_{\rm E}}{\pi_{\rm E}},
    \qquad
    \frac{v_{t,L}}{\mathrm{km\,s^{-1}}}
    = 4.74047
      \left(\frac{D_L}{\mathrm{kpc}}\right)
      \left(\frac{\mu_{\rm L}}{\mathrm{mas\,yr^{-1}}}\right),
\label{eq:lens_motion}
\end{equation}
where $\mu_{\rm L}=|\boldsymbol{\mu}_{\rm L}|$.

\begin{table*}[htbp!]
\begin{center}
\caption{Prior distributions for modelling the selected candidates.}
\begin{tabular}{p{1.5 cm} p{7.2 cm} p{1.8 cm} p{6.3cm}}
\hline \hline
Parameter & Prior distribution & Unit & Definition \\
\hline
$\log_{10}|u_0|$ & $\mathcal{U}(-2, 1)$ & -- & log (absolute value of the impact parameter)\\
$t_0$ & $\mathcal{U}(\min(t_{DR4}), \max(t_{DR4}))$ & decimal year & time of closest approach (rel. lin. motion)\\

$\log_{10}(t_{\rm E})$ & $\mathcal{U}(-2, 0.5)$ & years & log (event timescale)\\
$\log_{10}(\pi_{\rm E})$ &  $\mathcal{U}(-2.5, 0)$ & -- & log (microlensing parallax)\\
$\log_{10}(\theta_{\rm E})$ & $\mathcal{U}(-1, 1)$ & mas & log (Einstein radius)\\
$\varphi$ & $\mathcal{U}(0, 2\pi)$ & rad & direction of relative source--lens motion\\
$\mu_{\alpha*,S}$ & $\mathcal{N}(-3, 5)$ truncated to (-18, 12)& mas/yr & source proper motion in $\alpha \cos \delta$\\
$\mu_{\delta,S}$ & $\mathcal{N}(-5, 5)$ truncated to (-20, 10) & mas/yr & source proper motion in $\delta$\\

$\log_{10}\pi_S$ & $\mathcal{U}(-2, 0)$ & mas & log (source parallax)\\
$\Delta \alpha_{0,S}$ & $\mathcal{N}(\text{mean, std})$ truncated to \text{(min, max)} of $\Delta w$ data & mas & offset to source ref. position in $\alpha \cos \delta$\\
$\Delta \delta_{0,S}$ &  $\mathcal{N}(\text{mean, std})$ truncated to \text{(min, max)} of $\Delta w$ data  & mas & offset to source ref. position in $\delta$\\
$G_0$ & $\mathcal{N}(\text{median, std})$ truncated to \text{(min, max)} of $G$ data & mag & baseline magnitude \\
\hline
$f_s$ & $\mathcal{U}(0,1.2)$ & -- & fraction of flux from the source (optional)\\
\hline
\label{tab:joint_priors}
\end{tabular}
\tablefoot{$\mathcal{U}(a,b)$ denotes a uniform distribution with lower and upper bounds of a and b, respectively. $\mathcal{N}(\mu, \sigma)$ denotes a normal distribution with mean and standard deviation of $\mu$ and $\sigma$, respectively; ``mean'', ``median'', ``std'', ``min'' and ``max'' refer to the respective statistics on the dataset of observation points $G$ or $\Delta w$. In case of $|u_0|$, two runs are performed with the $u_0$ sign fixed within each run. Each event also has the fitting procedure performed with and without $f_s$ set as a free parameter. See Section~\ref{sec:fits} for detailed discussion.}

\end{center}
\end{table*}

\subsection{Joint photometry-astrometry fits}
\label{sec:fits}

\begin{figure}[h!]
	\includegraphics[width=\columnwidth]{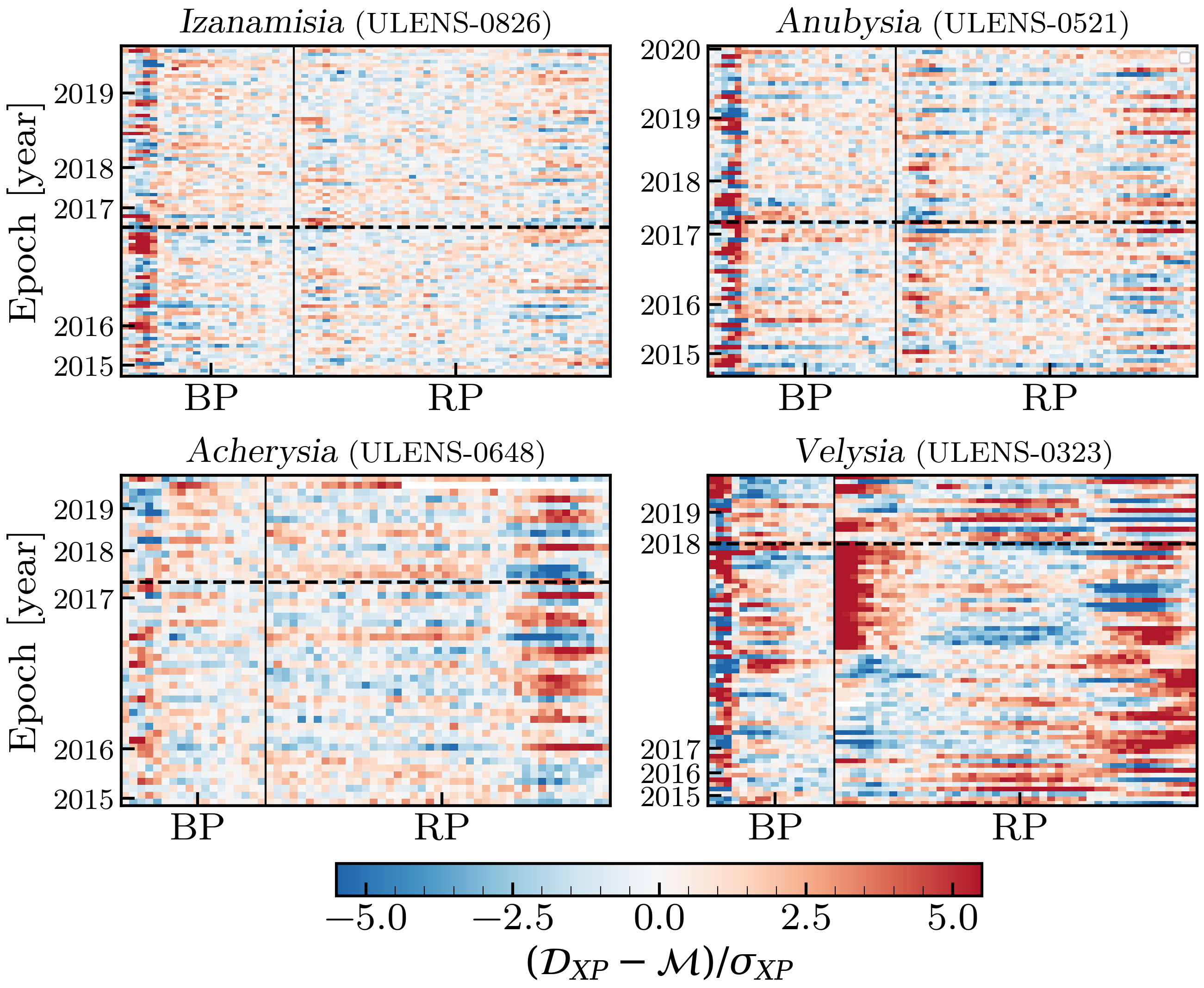}
    \caption{Evolution of single-epoch BP/RP spectra in time for the 4 golden + silver sample candidates. Each subplot shows residuals from a fit of a model $\mathcal{M}(\lambda, t) = \mathcal{S}(\lambda)  \cdot A(t)$ -- a fixed spectrum $\mathcal{S}$ rescaled by a constant $A$ for each epoch $t$. These residuals are sorted by time (each epoch contributes one pixel row, creating uneven spacing between ticks), with the epoch closest to $t_{0,50}$ marked with a dashed black line. $\mathcal{D}_{XP}, \ \sigma_{XP}$ (flux and its error) are as reported in the epoch BP/RP data. The top two spectra do not show changes of shape in time, ULENS-0648 has moderate variations in the spectrum shape, while BP/RP data for ULENS-0323 is clearly a combination of spectra of several stars, shifting to bluer wavelengths (excess signal near the BP-RP boundary) as the source is amplified. Strong patterns in these residual maps imply significant flux from neighbours within 3.5'' (size of the BP/RP windows).}
    \label{fig:xp_envi}
\end{figure}

The selected candidates were modelled using the inference tools provided in the \texttt{gaia-gleams} repository\footnote{\url{https://github.com/zofiakaczmarek/gaia-gleams}} \citep{Kaczmarek2026}. We used only $G$-band photometry, as Blue/Red Photometers are highly sensitive to neighbours and sky background (see Section~\ref{sec:add_data}; Figure~\ref{fig:xp_envi}); BP/RP points were found to be unreliable for microlensing events, which typically occur in dense fields, and needed to be significantly downweighted in the \gaia\ microlensing pipeline \citep{Wyrzykowski2023, GaiaDR4lensing}. The observations are transit-averaged and contain $G$ and $w$ values for each transit, by definition giving equal weighting of photometry and astrometry. We fit event parameters by maximizing Gaussian PDF log-likelihoods for the set of parameters, minimizing $-\log{\mathcal{L}_{\rm tot}} = - \ (\log\mathcal{L}_{G} + \log\mathcal{L}_{w})$. We used the dynamic nested sampling algorithm \citep{Higson2019} implemented by \citet{dynesty} in the {\tt dynesty} package. We used random walk sampling \citep{Skilling2006} with multiple bounding ellipsoids and 1000 initial live points. The stopping criterion was based on the remaining fractional evidence of 0.01, and 100\% of weight was allocated to the posterior distributions.  

We used priors adapted from \citet{KaczmarekMcGill2026} that are flat over the $\log_{10} t_{\rm E}$--$\log_{10} \pi_{\rm E}$--$\log_{10} \theta_{\rm E}$ space to support lens classification in this space. The only exception is the $u_0$ prior, which we retain as defined in \texttt{gaia-gleams} to avoid numerical instabilities in the fitting procedure occurring with crossing $u_0 = 0$, permitted by gaps in \gaia 's observing cadence. The priors are presented in Table \ref{tab:joint_priors}. We modelled each source with $u_0 > 0$ and $u_0 < 0$ separately; we then combined the modes using Bayesian evidence weighting, where typically the contribution of one of the modes became negligible.

We also modelled each source with $f_s$ set as a free parameter, where blending is assumed to be with the luminous lens and the photometric and astrometric datapoints are simulated using Eqs.~(\ref{eq:ampl_blend}-\ref{eq:displacement_blend}). We calculated the Bayes factor BF between the luminous and dark lens models using the re-weighted posteriors, and chose the luminous lens model if BF $ > 10$.

For the best selected events, to assess the probability of the lens being dark, we used posterior samples from the luminous-lens fit. We conducted a test similar to \texttt{DarkLensCode}\footnote{\url{https://github.com/BHTOM-Team/DarkLensCode}}  \citep{Howil2025}, but directly sampling the inferred $M_L, \ D_L$ posterior distributions instead of drawing missing values from a Galactic model. We use \texttt{DarkLensCode} functions based on \citet{Mamajek}\footnote{Relevant tables are accessible at \url{https://www.pas.rochester.edu/~emamajek}.} to derive the $G$ magnitude expected from a main sequence star at the given mass and distance. For each sample, we compare this $G_\star = G(M_L, D_L)$ value with an upper limit on allowed lens brightness $G_{L, \text{lim}}$, i.e., $G$ magnitude derived from the sample's $(G_0, \ f_s)$ assuming all extra flux ($1 - f_s$ of total flux) is to be attributed to the lens. As microlensing events often occur in low-latitude, dust-affected fields, and extinction could obscure some of the lens light, an option of accounting for extinction was added to \texttt{DarkLensCode} \citep{Kaczmarek2022}, assuming a pessimistic scenario of $D=8$ kpc -- the distance to the Galactic Center. Here, we similarly use a conservative extinction limit provided by \texttt{ag} values in the \texttt{gaia\_source} table \citep{Creevey_2026}. These values, which we designate as $A_{G,ul}$ (upper limit), correspond to extinction integrated over the line of sight towards the light source (situated at $D_S > D_L$).

    \begin{figure*}
    \includegraphics[width=2\columnwidth]{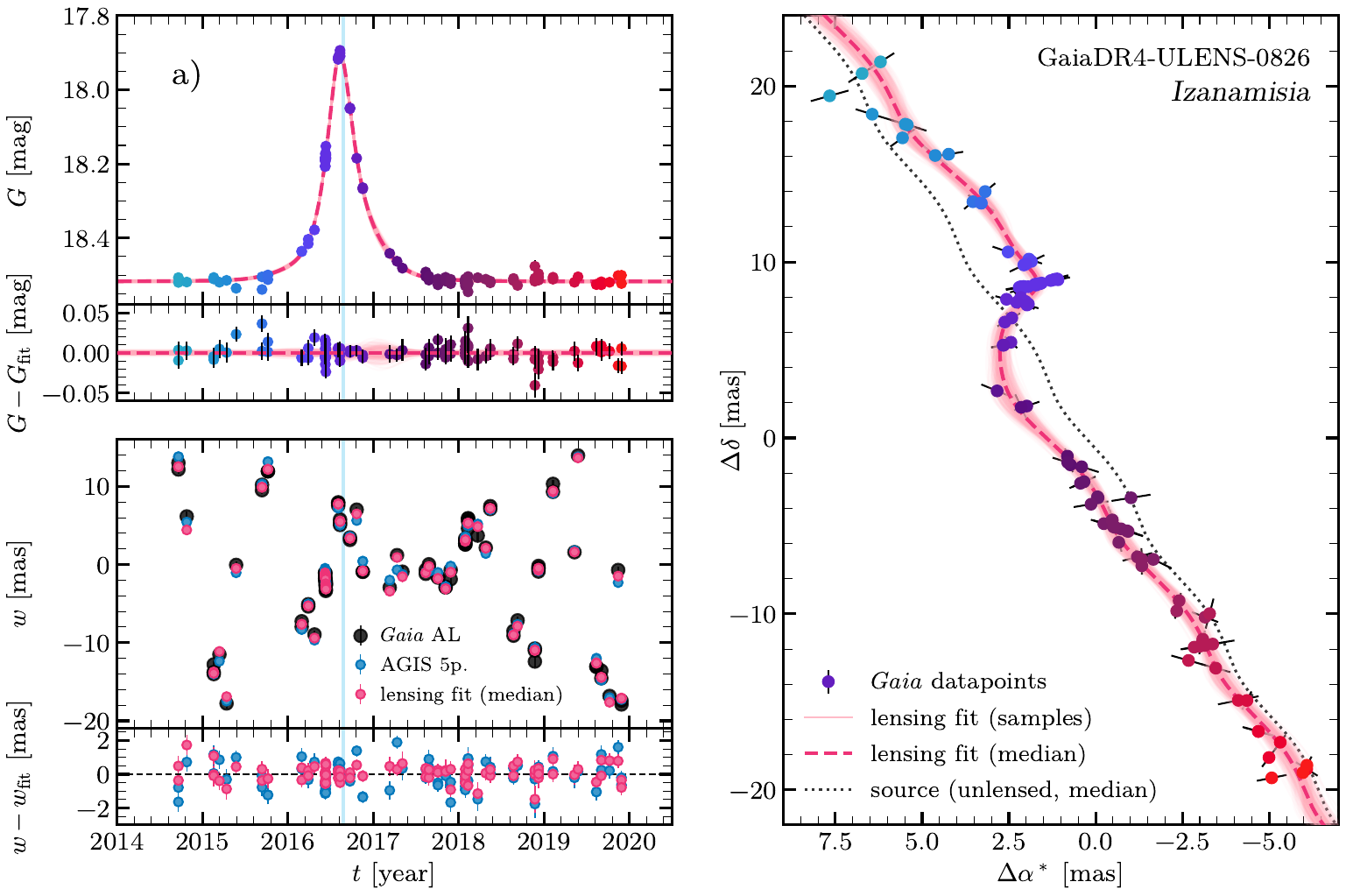}
	\includegraphics[width=2\columnwidth]{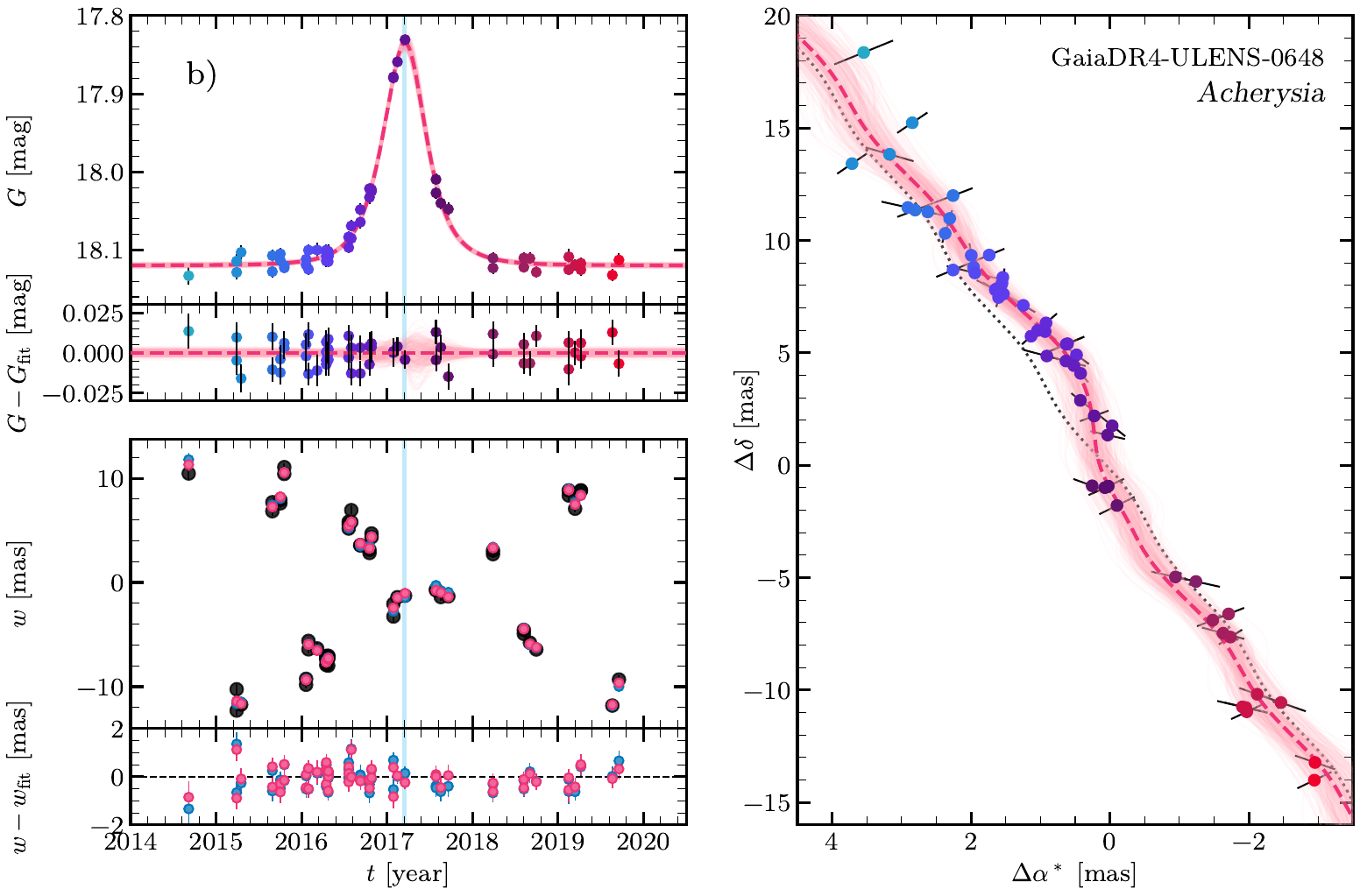}
    \vspace{-0.38cm}
    \caption{Summary of fit results for selected events. Top left: photometric time-series data and residuals from the lensed model, assuming parameters at median values from samples. Bottom left: astrometric time-series data, residuals from the median lensed model, and residuals from the nominal AGIS solution. Right: reconstructed 2D track. In the photometric and 2D plots, marker colours track time, and 300 randomly selected samples are overplotted to represent uncertainties. Event name and lens name are provided for each set of plots.}
    \label{fig:selected_sample_1}
    \end{figure*}

\begin{figure}[h!]
\includegraphics[width=\columnwidth]{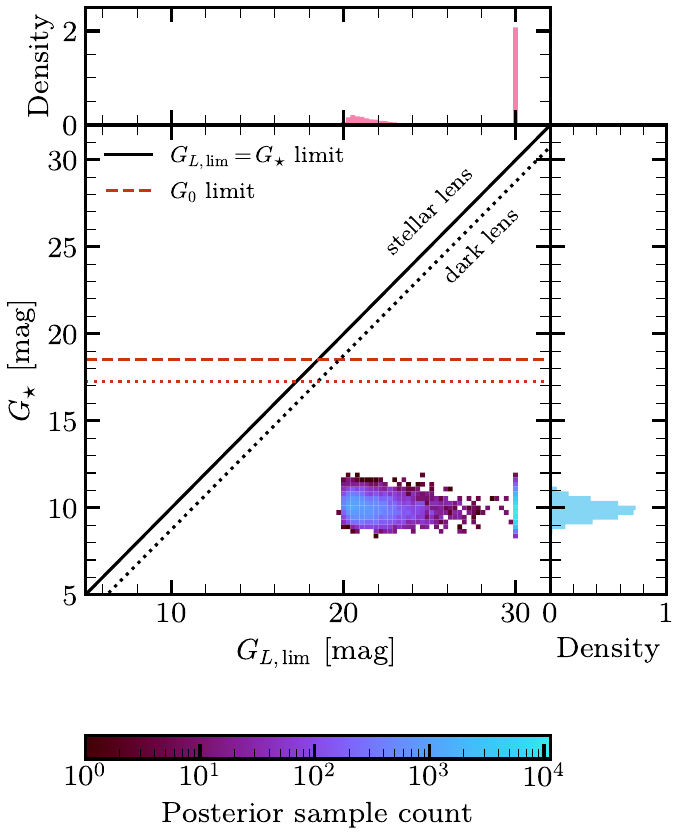}
\caption{\texttt{DarkLensCode} analysis results for the black hole lens \textit{Izanamisia}. Each posterior sample from modelling the luminous lens scenario is assigned a ($G_{\star}, \ G_{L,\text{lim}}$) point derived from its corresponding ($M_L, \ D_L, G_0, f_s$) values (see Section~\ref{sec:fits} for details). The samples with unphysical $f_s > 1$ values are assigned a $G_{L,\text{lim}}$ of 30. The results of drawing 100\,000 samples are shown as a 2D histogram with 1D projections. The solid black diagonal line corresponds to $G_{\star} = G_{L,\text{lim}}$ and separates `dark lens' and `stellar lens' regions. The horizontal red dashed line corresponds to $G_{\star} = G_0$ and shows the hard limit on any (source, lens, neighbour) flux imposed by the event baseline. The dotted lines are the respective limits shifted by $-A_{G,ul}$, where $A_{G,ul}$ is the extinction towards the light source from the \gaia\ astrophysical parameter pipeline \citep{Creevey_2026}. We strongly exclude the scenario of \textit{Izanamisia} being a luminous lens, as in this scenario its expected observable magnitude would be $G_{\star} \approx 10$ -- far outshining both the $G_0 = 18.5$ baseline and the allowed $G_{L, \text{lim}} \in (20, 30)$ values.}
\label{fig:DLC_izanamisia}
\end{figure}

\section{Results}
\label{sec:candidates}

\subsection{Summary of fit results}

We derive the physical lens parameters $M_L, \ D_L, \ v_{t,L}$ from Eqs. (\ref{eq:lens_mass}-\ref{eq:lens_motion}). We present the fit results for all 28 events, including median values and 1$\sigma$ confidence intervals, in Table~\ref{tab:posterior}. On the basis of inferred masses, data quality and flags, and the criterion of having significant astrometric microlensing signal in \gaia\ ($\theta_{\rm E}$ not consistent with 0 within 3$\sigma_{-}$), we select best dark remnant candidate samples at three tiers, which we describe in detail in Sections \ref{sec:golden}--\ref{sec:bronze}.

We show all modelled candidates in the $\log_{10} t_{\rm E}$--$\log_{10} \pi_{\rm E}$--$\log_{10} \theta_{\rm E}$ space of observable parameters in Figure~\ref{fig:param_space}. For comparison, we also overplot the position of the only isolated black hole known until now, OB110462, using its parameters reported by \citet{Lam2023}. Events from our selected samples are well-consistent with the expected black hole lens distribution (or, for the two with lower lens masses, black hole/neutron star distributions) in all projections. Several of the events are also within the expected black hole lens distribution in some 2D projections -- especially the photometric observables ($\log_{10} t_{\rm E}$, $\log_{10} \pi_{\rm E}$) -- but were not ultimately included in the selected samples, mainly due to having $\theta_{\rm E}$ consistent with 0 within 3$\sigma$. Some of those events may still have black hole lenses, but their astrometric microlensing signal has low significance in \gaia\ data -- typically due to low astrometric data quality (faint sources or Bulge fields) -- and cannot confirm their nature. We also note that our `golden' event, GaiaDR4-ULENS-0826 (lens: \textit{Izanamisia}), is situated very close to OB110462 in $\log_{10} \pi_{\rm E}$--$\log_{10} \theta_{\rm E}$ space.

    \begin{figure*}
    \includegraphics[width=2\columnwidth]{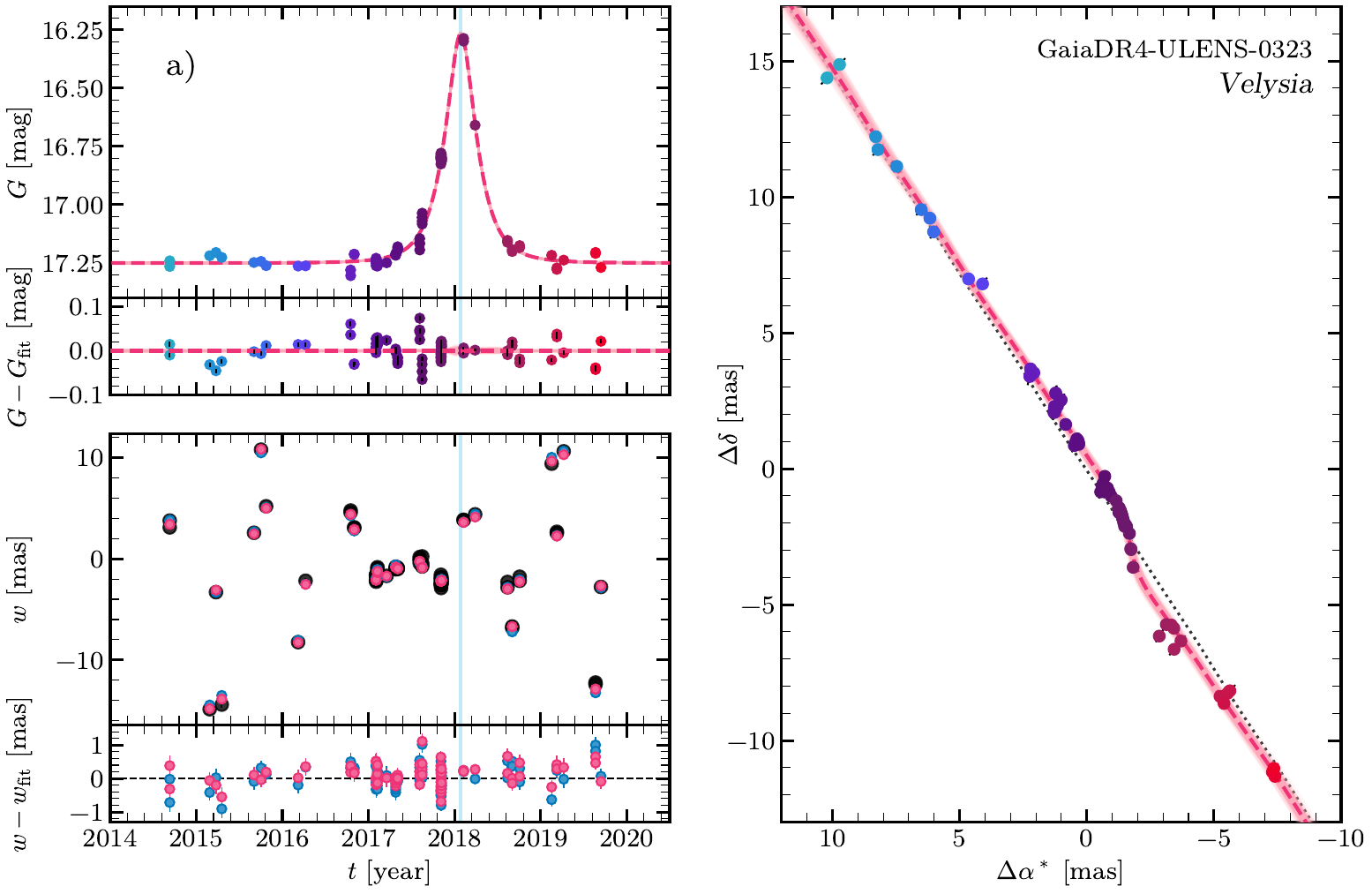}
    \includegraphics[width=2\columnwidth]{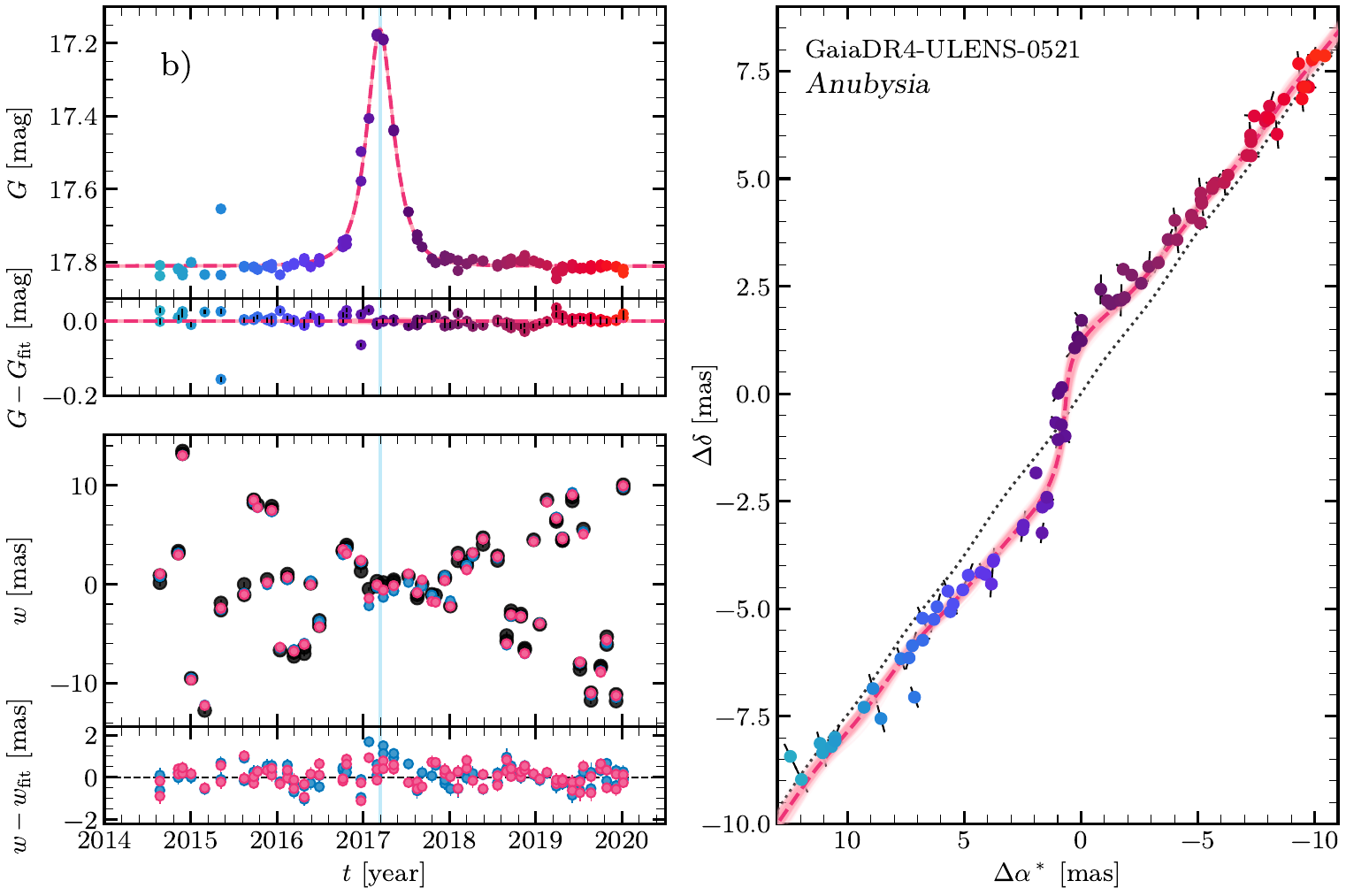}
    \caption{As Figure~\ref{fig:selected_sample_1}, for the next two selected candidates.}
    \label{fig:selected_sample_2}
    \end{figure*}

\subsection{The 5.44 $M_\odot$ black hole \textit{Izanamisia}}
\label{sec:golden}
The sole black hole with a precise ($\lesssim$15\%) mass measurement in our sample is \textit{Izanamisia}, the lens of the GaiaDR4-ULENS-0826 event. With a mass of $5.44^{+0.82}_{-0.70} M_\odot$ and distance of $1.51_{-0.29}^{+0.40}$ kpc, it is among the nearest and least massive black holes known.

In Figure~\ref{fig:selected_sample_1}a, we show the fits of the microlensing model to the photometric and astrometric time-series data. We also use the \texttt{astromet.py}\footnote{\url{https://github.com/zpenoyre/astromet.py}} code \citep{Penoyre2022} to visualise the reconstructed 2D on-sky unlensed and lensed tracks of the light source. We note that these 2D tracks are simply a visualisation and do not accurately represent the fitting procedure: only the AL (indicated by the directions of errorbars) positions of datapoints are plotted with direct use of \gaia\ data and have associated errors, while the AC positions are assumed from the model; the actual fitting is done solely in the 1D space of $w(t)$.

This source has a \gaia -reported RUWE of 1.085 and astrometric excess noise of 0.41, indicating extra signal beyond the 5-parameter solution. Despite being relatively faint ($G_0 = 18.5$ mag), it has high-quality astrometric time-series data (see Figure~\ref{fig:selected_sample_1}a). Any contamination of astrometric data for this event is highly unlikely. The model without blending is highly preferred (with negative $\log_{10}$(BF)), and fits with relaxed $f_s$ return $f_{s,50}$ = 1.02. The values of IPD columns for this source (Table~\ref{tab:flags}) are (0.04, 0, 0, 0); its epoch BP/RP data is well-fitted by a single-spectrum model (see Figure~\ref{fig:xp_envi}).

The results of the dark lens test are shown in Figure~\ref{fig:DLC_izanamisia}. The code returns a 100.00\% dark lens probability; none of the $100\,000$ samples fall within the region where the stellar lens is allowed, even after applying the conservative extinction correction. The smallest lower-limit difference between allowed extra flux and main-sequence lens flux $\Delta G_{ll} := G_{L, \text{lim}} - (G_\star + A_{G, ul})$ found in all samples is $7.1$ mag. The unambiguous dark lens classification, together with its high and precisely measured mass, establishes the nature of \textit{Izanamisia} as a black hole.

\begin{figure*}
	\includegraphics[width=2\columnwidth]{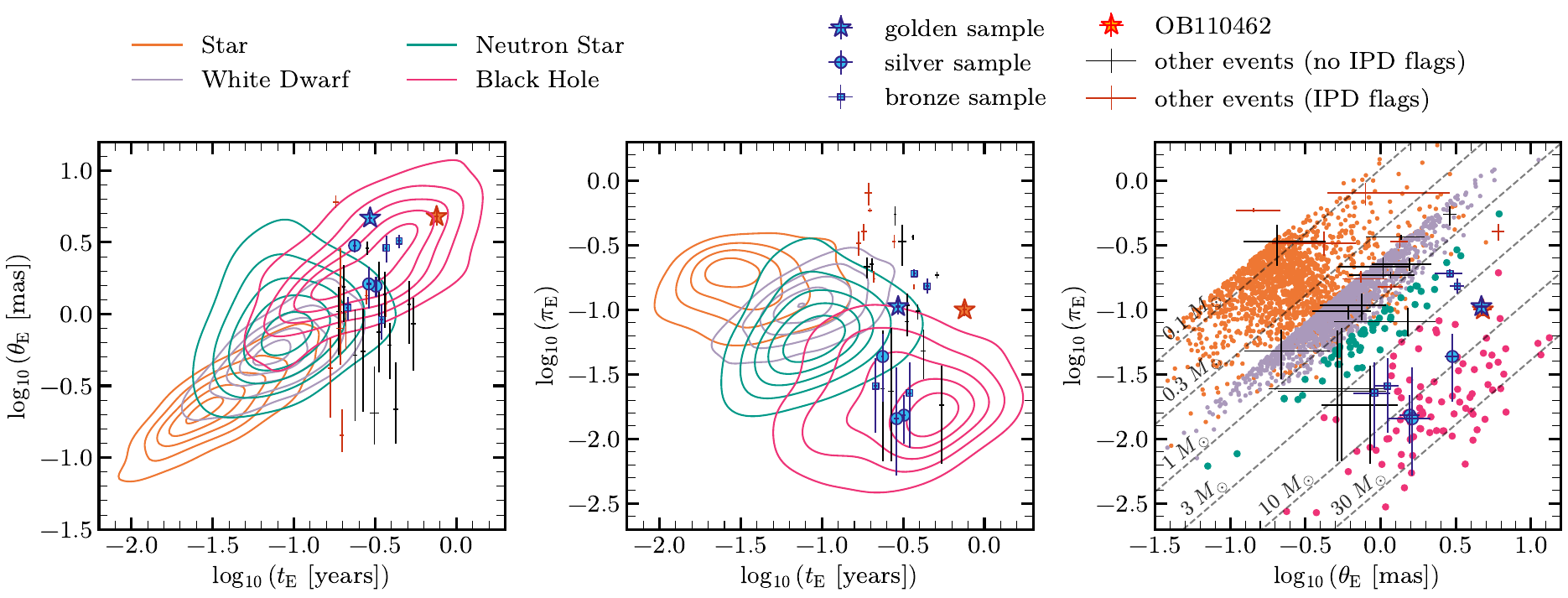}
    \caption{Inferred parameters for \gaia\ DR4 dark lens candidates in the $\log_{10} t_{\rm E}$--$\log_{10} \pi_{\rm E}$--$\log_{10} \theta_{\rm E}$ space. Similarly to e.g., \citet{Lam2020, Lam2022b, Lam2022}, we also represent simulated star and remnant lenses in this space: in the left and center panels, simulated events are represented by Gaussian KDE contours, while in the right panel, samples from each class are distributed diagonally and simulated events are represented by points of the corresponding colour instead. The simulated event sample consists of all photometrically detectable events from \citet{Kaczmarek2026}; their per-class distributions are plotted using the \texttt{popclass} package \citep{popclass}. Events from the \citet{GaiaDR4lensing} sample of 28 dark remnant (neutron star or black hole) lens candidates are overplotted according to their median parameters from fit samples; errorbars represent 16--84$^\text{th}$ percentiles. Events from our golden (i.e., the black hole \textit{Izanamisia}), silver, and bronze samples are distinguished by their marker shapes (star, circle, and square, respectively); other events are plotted with purple (if they trigger our `contaminated astrometry' flag) or grey (otherwise) lines. For reference, the isolated black hole OB110462 (parameter values and confidence intervals from the reanalysis by \citealt{Lam2023}) is represented by an orange star. (As \textit{Izanamisia} has similar event parameters to OB110462 with the exception of a shorter timescale, their markers overlap in the $\log_{10} \theta_{\rm E}-\log_{10} \pi_{\rm E}$ plot.)\\
    %
    }
    \label{fig:param_space}
\end{figure*}

Finally, we also classify the lens \textit{Izanamisia} in the 3D $\log_{10} t_{\rm E}-\log_{10} \theta_{\rm E}-\log_{10} \pi_{\rm E}$ space using $20\,000$ posterior samples with the \texttt{popclass} lens classification software \citep{popclass}, using the \citet{Kaczmarek2026} simulated \gaia\ DR4 photometric microlensing catalogue as the model to build the classifier (see Figure~\ref{fig:param_space}). We obtain a 99.7\% probability of the lens being a black hole.

No additional data was found for this event by crossmatching with other photometric surveys (see \href{https://gea.esac.esa.int/archive/documentation/GDR4/Data_analysis/chap_cu7var/sec_cu7var_ml/}{Gaia DR4 Documentation: Microlensing}), although it also appears in the DR3 microlensing catalogue \citep{Wyrzykowski2023} as GaiaDR3-ULENS-197. We recommend further follow-up observations to obtain additional information on the lens. X-ray follow-up would provide highly valuable constraints on black hole accretion, whether with a detection or upper limit, as in the case of dormant black holes Gaia BH1-3 \citep{Rodriguez2024, Cappelluti2024} and the isolated black hole OB110462 \citep{Mereghetti2025}. Further observations of the source (e.g., high-precision imaging or spectroscopy) would also help constrain its 5-parameter solution and in turn lens parameters; in particular, \gaia\ DR5 will provide a 2$\times$ longer baseline and significantly tighten constraints on the astrometric solution. 

\subsection{Silver sample}

Candidates in this sample also have mass measurements indicative of a black hole nature: $13.1_{-8.1}^{+23.6}$, $12.6_{-4.0}^{+8.4}$, and $8.5_{-2.9}^{+10.3}M_\odot$. However, their masses are much more uncertain due to weak constraints on parallax, which have been expected to be the bottleneck for lens mass determination with \gaia\ \citep{Kaczmarek2026}. All these candidates have observable parameters within the expected black hole distribution (see Figure~\ref{fig:param_space}) and slightly increased RUWE (1.03, 1.11 and 1.15); their astrometric excess noise values are (0, 0.26, 0.36). Their fits to time-series data are shown in Figures~\ref{fig:selected_sample_1}b, \ref{fig:selected_sample_2}a, and \ref{fig:selected_sample_2}b.

Despite having an indication of contaminated astrometry (harmonic amplitude of 0.29), \textit{Velysia} is included in the sample as a promising candidate. The event, GaiaDR4-ULENS-0323, is relatively bright ($G_0 = 17.2$ mag) and has visible unmodelled variability in its photometric residuals; interestingly, the light source is a known ellipsoidal variable, OGLE-BLG-ELL-010538 \citep{Soszynski2016}. Therefore, its very well-modelled baseline variability can be leveraged to strongly constrain blending \citep{Wyrzykowski2006}. Its period (73 days) is short compared to the DR4 baseline; intrinsic brightness changes could potentially inflate the harmonic amplitude by aliasing with characteristic scanning law periods \citep[see e.g.,][for analysis of spurious, scanning-law connected periods in \gaia ]{Holl2023}. However, contamination by neighbour flux is also plausible, as the source is located very centrally in the Galactic bulge ($l = -1.16^{\circ}, \ b = -2.81^{\circ}$); visual examination of the environment in ESASky\footnote{\url{https://sky.esa.int/esasky/}} and BP/RP spectra (Figure~\ref{fig:xp_envi}) reveal bright neighbours within a few arcseconds. It remains unclear to what extent our adopted data cleaning procedure, based on transit- and CCD-level flags (Section~\ref{sec:data}), mitigates contamination from neighbouring sources. As the community gains more experience with \gaia\ DR4 time-series astrometry, a better understanding of such contamination and its mitigation is expected to emerge. There is also OGLE EWS \citep{OGLEIV} data\footnote{\url{https://ogle.astrouw.edu.pl/ogle4/ews/2018/blg-0417.html}} available for this event during its amplification, which has good visual agreement with the ($f_s = 1$, no-parallax, PSPL) model, promising for the black hole lens interpretation; however, this data cannot be used for modelling without permission and thus is not available to this analysis. In summary, GaiaDR4-ULENS-0323 is a particularly compelling target for a comprehensive analysis: jointly modelling baseline variability, microlensing, and possible contamination from neighbouring sources.

GaiaDR4-ULENS-0521 (lens: \textit{Anubysia}) has also been detected by OGLE. A future analysis incorporating OGLE data could provide strong parallax constraints and -- combined with our $\theta_{\rm E}$ measurement from \gaia\ data ($3.00_{-0.29}^{+0.28}$ mas) -- a precise mass measurement. Its baseline is $G_0 = 17.8$ mag; its data is also uncontaminated by neighbours, even in BP/RP epoch spectroscopy (Figure~\ref{fig:xp_envi}), owing to its position in the Galactic disk ($l = -72.9^{\circ}, \ b = -2.27^{\circ}$). No additional data was found for GaiaDR4-ULENS-0648 (lens: \textit{Acherysia}), which is fainter ($G_0 = 18.1$ mag) and situated in the Galactic disk, relatively close to the Galactic bulge ($l = -17.0^{\circ}, \ b = 1.89^{\circ}$). Further observations of all three of these lenses, including at X-ray wavelengths, would be of considerable scientific interest.

The dark lens test (analogous to Figure~\ref{fig:DLC_izanamisia}) was also conducted for these events. \textit{Acherysia} returns a 94.59\% dark lens probability with $A_G=0$ and 58.02\% under the conservative extinction limit -- the estimates vary strongly as extinction ($A_{G,ul}$ = 3.96) is particularly high at this source's low-latitude ($b = 1.9^{\circ}$) position. We emphasise that this probability was obtained under several conservative assumptions. In addition to overestimating extinction, we draw samples from the luminous lens model -- which for this event has a wide and poorly constrained $f_s$ distribution, but is clearly rejected ($\log_{10}(\text{BF})$ = -0.92) in favour of the simpler model with $f_s$ fixed at 1.

\textit{Velysia} returns dark lens probabilities of 99.77\% without extinction and 95.36\% in the conservative extinction limit, even given its proximity to the Galactic Center. \textit{Anubysia}, similarly to \textit{Izanamisia}, has all $100\,000$ samples within the dark lens region both with and without added extinction.

We also classify all three `silver sample' lenses with the \texttt{popclass} lens classification software, using the same setup as in Section~\ref{sec:golden}. For \textit{Acherysia}, we obtain a 51.4\% probability of the lens being a black hole (1.6\% - neutron star, 2.8\% - white dwarf, 44.2\% - star, 0.0\% - none, i.e. not consistent with the model) given its posterior samples and the underlying Galactic model. For \textit{Velysia}, we obtain a 99.9\% probability of the lens being a black hole. \textit{Anubysia} yields a 99.5\% probability of being a black hole.

\subsection{Bronze sample}
\label{sec:bronze}
All lenses in this sample have significant astrometric microlensing signal in the nested sampling fit results (well-constrained $\theta_{\rm E} $). They have median masses in the 1.86-4.9 $M_\odot$ range; the more massive two could be black holes or high-mass neutron stars, the other two are neutron-star candidates. However, all of these events are also flagged for likely contaminated astrometry, with the first two only slightly exceeding the threshold (with harmonic amplitudes of 0.14 and 0.13) and the following two having multiple heightened indicators of non-single LSF. 

Event GaiaDR4-ULENS-0263 (lens: \textit{Arawnisia}) is the only one with the luminous-lens solution preferred; though its $f_{s, 50}$ is 0.997, it has a significant secondary mode with $f_s \in (0.8, 0.9)$. This event will be analysed in detail including additional data in an upcoming study (Wicker et al. in prep.) -- therefore, here we limit analysis of this data to a short outline. It has additional data from the Zwicky Transient Facility \citep[ZTF;][]{ZTF}, spanning 2018--2026. Joint photometric modelling of both datasets (priors as in Table~\ref{tab:joint_priors} with photometric parameters only and separate $f_s$, $m_0$ per band) converges to the secondary mode of the \gaia -only $f_s$ distribution, yielding $f_{s, G, 50} = 0.89$. The extra flux is unlikely to be coming from the luminous lens, as at the distance and mass ranges allowed from the samples, it would be brighter than or comparable to the $G_0 = 17.0$ baseline; contamination from neighbours is the most plausible explanation (though a close remnant + MS star binary lens could be considered). Unlike modelling the luminous lens, which only requires adding one extra parameter, modelling astrometric tracks blended with unrelated neighbours is a highly multi-dimensional problem, which is extremely difficult to constrain with AL samples of $\approx$100 points at $\sim$mas precision.

Similarly, the latter two events in the sample, GaiaDR4-ULENS-0555 (lens: \textit{Asphodelysia}) and GaiaDR4-ULENS-0559 (lens: \textit{Erebysia}), have been detected by OGLE \citep{OGLEIV}; this data is not available to this analysis, but may provide tighter constraints on their photometric parameters in the future. Most importantly, to determine the nature of the astrometric deviation, possible contamination by unresolved neighbours must be considered. If there is significant influence of neighbours on astrometric data, it must be removed to extract pure microlensing signal, e.g. by analysing image-level data \citep[e.g.,][]{Sahu2022, Lam2022, Harrison2023}.

\subsubsection{Other events}
Four lenses have inferred median $M_L > 1 M_\odot$, but are not included in the samples listed above. For three of these lenses (\textit{Ereshkysia}, \textit{Osirysia}, \textit{Hadysia} and \textit{Amokysia}), joint fits return $\theta_E$ values consistent with 0, indicating that the astrometric microlensing effect has low significance in the AL data. In result, their masses are highly uncertain and the lens nature cannot be determined from astrometry. This does not imply that these lenses are not remnants; in fact, based on their parameters available from photometric data alone ($t_{\rm E}, \ \pi_{\rm E}$), they emerge as promising black hole candidates (see Figure~\ref{fig:param_space}). Rather, their astrometric data is too limited to provide useful constraints on the microlensing signal, due to the sources being faint ($G_0 \approx$ 19 mag), situated in very dense and sparsely visited Galactic bulge fields, or both.

Additionally, the GaiaDR4-ULENS-0559 event (whose lens is \textit{Ereshkysia}) is the longest in our sample. As the event spans the majority of the DR4 timespan, it is difficult to establish a baseline, and unclear whether it has returned to baseline within DR4. According to our best-fit model, the lightcurve should become flat in 2019. The event has available data in VIRAC2 \citep{Smith2024}, which shows a flat lightcurve before DR4 (2010-2014), but still no return to baseline at the last VIRAC2 epochs in mid-2019; this effect is more pronounced than in \gaia\ $G$ photometry, which has low signal-to-noise levels as the source is faint ($G_0$ > 18 mag). Ultimately, this event could be an `imposter' (i.e., intrinsic variable) or a long, asymmetric (e.g., binary) event still ongoing at the end of the DR4 timespan. More observations, e.g. with the \gaia\ DR5 baseline, are needed to determine its nature. 

For the final lens with median $M_L > 1 M_\odot$, \textit{Balorysia}, event parameters are well-constrained and return a mass consistent with a neutron star. However, it is one of two (alongside \textit{Hecatysia}) lenses in our sample with astrometry origin listed as the SEAPipe \citep{Harrison2023, Harrison2026} pipeline for secondary sources and not the default AGIS pipeline. Different source IDs for its photometry and astrometry are reported. By definition, as an outcome of SEAPipe, this event is blended in \gaia\ (has multiple sources within single windows); therefore, the derived $\theta_{\rm E}$ is not directly interpretable to calculate $M_L$. Instead, further investigation of this event is required, e.g., by analysing observations on the image level.

\section{Discussion and conclusions}
\label{sec:discussion} 

In this work, we analysed 28 microlensing events designated as dark remnant (neutron star or black hole) candidates in the \gaia\ DR4 microlensing catalogue \citep{GaiaDR4lensing}. We used joint fits to astrometric and photometric time-series data to infer multidimensional posterior distributions of event parameters. We conclude that \textit{Izanamisia}, the lens of the GaiaDR4-ULENS-0826 event, is an isolated stellar-mass black hole with precise measurements of mass -- $5.44^{+0.82}_{-0.70} M_\odot$ -- and distance -- $1.51_{-0.29}^{+0.40}$ kpc.

We report on three further `silver sample' black holes. Their events yield wider lens mass confidence intervals, as their microlensing parallax is determined less precisely than in the GaiaDR4-ULENS-0826 event. Therefore, a lower-mass (e.g., neutron star lens) solution is still allowed. Nevertheless, both the lens mass posteriors and the results from two complementary lens classification methods (\texttt{popclass}; \citealt{popclass} and \texttt{DarkLensCode}; \citealt{Howil2025}) indicate a markedly high probability that these events have black hole lenses. Their nature can be confirmed in the future by incorporating follow-up observations or existing datasets that were not available to this analysis.

Finally, we select four `bronze sample' candidates. These events have significant signal in time-series astrometry leading to black hole or neutron star lens solutions; however, we advise caution as their astrometric microlensing solutions are less reliable than those of `golden/silver sample' events due to data quality issues.

We make extensive use of the diverse \gaia\ DR4 data products \citep{GaiaDR4main}, including epoch astrometry, epoch photometry, image processing flags, epoch BP/RP spectra, and astrophysical parameters. This dataset allows us to create a data processing routine that minimizes contamination without compromising microlensing signal, and analyse the possible impact of close ($\sim10^2-10^3$ mas) neighbours on photometric and astrometric data quality. In addition to constraining the influence of neighbours, we also analyse the scenario where the lens is luminous and cannot be resolved from the source.

Our candidate selection is based on filtering for significant astrometric microlensing signal and data quality, lens mass measurement, and excluding luminous-lens scenarios. Independently of this selection, we also assess the probability of selected lenses being black holes with two independent software packages for lens classification: \texttt{popclass} \citep{popclass} and \texttt{DarkLensCode} \citep{Howil2025}. These classifiers rely on different methods: \texttt{popclass} probes the posterior distributions of observable parameters ($t_{\rm E}, \ \pi_{\rm E}, \ \theta_{\rm E}$) and compares them with Galactic simulations without relying on blend light constraints, while \texttt{DarkLensCode} checks whether a main-sequence star defined by ($M_L, \ D_L$) would exceed the allowed lens flux. Nevertheless, their results are consistent: they return $\approx 100\%$ black hole probabilities for the objects \textit{Izanamisia}, \textit{Anubysia} and \textit{Velysia}, and $\gtrsim$ 50\% black hole probability for \textit{Acherysia}.

\gaia\ DR4 has provided a rich, diverse dataset, which is only starting to be explored. Our results can be used in combination with measurements from future analyses, yielding more confirmed black hole candidates. For example, $\pi_{\rm E}$ measurements from ground-based surveys \citep[e.g.,][]{OGLEIV, Kim2018, Smith2024} can be combined with our $\theta_{\rm E}$ measurements to increase the determination of mass precision. In the discussion of our events, we have indicated particularly promising directions for future work, including image-level processing of \gaia\ DR4 \texttt{epoch\_image} data, the use of archival datasets and follow-up observations.

We have recovered an unambiguous isolated black hole, and several further strong black hole candidates, from the sample of dark remnant lens candidates selected solely on the basis of the DR4 microlensing pipeline output \citep{GaiaDR4lensing}. This proves the pipeline's efficiency as an initial filter to identify objects of high interest within large samples of data \citep{Pucek2026}. It is consistent with the results on simulated data, which show good performance of the pipeline in recovering event parameters, especially for high-$\theta_{\rm E}$, unblended events \citep{Pucek2026}. As the next step, our more detailed analysis enabled us to identify solutions that better reproduce the data and yield tighter parameter constraints -- for example, narrowing down the mass measurement of \textit{Izanamisia} from $5.9_{-2.8}^{+11.3} M_\odot$ to $5.44^{+0.82}_{-0.70} M_\odot$. 

Our results on isolated compact objects can inform future studies of the remnant mass distributions, including the disputed mass gap \citep[e.g.,][]{WyrzykowskiMandel2020} or initial-final mass relations \citep[e.g.,][]{Rose2022}. Their Galactic positions and orbit constraints can inform useful insights on the dynamical evolution of black holes \citep[e.g.,][]{Jonker, Sweeney2022}. Natal kick velocity distributions of compact objects can be constrained from microlensing \citep{Andrews2022, Koshimoto2024, Kaczmarek2026b}, both from population distributions in the observable parameter space and directly from transverse velocities. In particular, for the black hole with precisely measured parameters, \textit{Izanamisia}, we provide a well-constrained transverse velocity of $v_L = 143_{-26}^{35}$ km/s. Velocity measurements of isolated black hole lenses are particularly valuable: unlike in the case of neutron stars or white dwarfs, microlensing is the only channel that can provide them. In this context, even a single event can provide valuable model constraints \citep[e.g.,][]{Andrews2022, Koshimoto2024}.

In summary, \gaia\ has already demonstrated its tremendous potential for the discovery and characterisation of black holes through previously elusive channels \citep[e.g.,][]{GaiaBH2, GaiaBH1, GaiaBH3}. In combination with \citet{Mazeh2026}, our results enrich \gaia 's treasure trove of dormant black holes, including the addition of the second known unambiguous isolated black hole. Further exploitation of the unparalleled \gaia\ DR4 dataset will expand the census of this hidden population and shed new light on its demographics, formation, and evolution. We intend to make all posterior distribution data files publicly available upon the acceptance of this paper to enable further analysis of this event sample.

\bibliographystyle{aa}
\bibliography{refs}

@ARTICLE{thegaiamission,
       author = {{Gaia Collaboration} and {Prusti}, T. and {de Bruijne}, J.~H.~J. and {Brown}, A.~G.~A. and {Vallenari}, A. and {Babusiaux}, C. and {Bailer-Jones}, C.~A.~L. and {Bastian}, U. and {Biermann}, M. and {Evans}, D.~W. and {Eyer}, L. and {Jansen}, F. and {Jordi}, C. and {Klioner}, S.~A. and {Lammers}, U. and {Lindegren}, L. and {Luri}, X. and {Mignard}, F. and {Milligan}, D.~J. and {Panem}, C. and {Poinsignon}, V. and {Pourbaix}, D. and {Randich}, S. and {Sarri}, G. and {Sartoretti}, P. and {Siddiqui}, H.~I. and {Soubiran}, C. and {Valette}, V. and {van Leeuwen}, F. and {Walton}, N.~A. and {Aerts}, C. and {Arenou}, F. and {Cropper}, M. and {Drimmel}, R. and {H{\o}g}, E. and {Katz}, D. and {Lattanzi}, M.~G. and {O'Mullane}, W. and {Grebel}, E.~K. and {Holland}, A.~D. and {Huc}, C. and {Passot}, X. and {Bramante}, L. and {Cacciari}, C. and {Casta{\~n}eda}, J. and {Chaoul}, L. and {Cheek}, N. and {De Angeli}, F. and {Fabricius}, C. and {Guerra}, R. and {Hern{\'a}ndez}, J. and {Jean-Antoine-Piccolo}, A. and {Masana}, E. and {Messineo}, R. and {Mowlavi}, N. and {Nienartowicz}, K. and {Ord{\'o}{\~n}ez-Blanco}, D. and {Panuzzo}, P. and {Portell}, J. and {Richards}, P.~J. and {Riello}, M. and {Seabroke}, G.~M. and {Tanga}, P. and {Th{\'e}venin}, F. and {Torra}, J. and {Els}, S.~G. and {Gracia-Abril}, G. and {Comoretto}, G. and {Garcia-Reinaldos}, M. and {Lock}, T. and {Mercier}, E. and {Altmann}, M. and {Andrae}, R. and {Astraatmadja}, T.~L. and {Bellas-Velidis}, I. and {Benson}, K. and {Berthier}, J. and {Blomme}, R. and {Busso}, G. and {Carry}, B. and {Cellino}, A. and {Clementini}, G. and {Cowell}, S. and {Creevey}, O. and {Cuypers}, J. and {Davidson}, M. and {De Ridder}, J. and {de Torres}, A. and {Delchambre}, L. and {Dell'Oro}, A. and {Ducourant}, C. and {Fr{\'e}mat}, Y. and {Garc{\'\i}a-Torres}, M. and {Gosset}, E. and {Halbwachs}, J. -L. and {Hambly}, N.~C. and {Harrison}, D.~L. and {Hauser}, M. and {Hestroffer}, D. and {Hodgkin}, S.~T. and {Huckle}, H.~E. and {Hutton}, A. and {Jasniewicz}, G. and {Jordan}, S. and {Kontizas}, M. and {Korn}, A.~J. and {Lanzafame}, A.~C. and {Manteiga}, M. and {Moitinho}, A. and {Muinonen}, K. and {Osinde}, J. and {Pancino}, E. and {Pauwels}, T. and {Petit}, J. -M. and {Recio-Blanco}, A. and {Robin}, A.~C. and {Sarro}, L.~M. and {Siopis}, C. and {Smith}, M. and {Smith}, K.~W. and {Sozzetti}, A. and {Thuillot}, W. and {van Reeven}, W. and {Viala}, Y. and {Abbas}, U. and {Abreu Aramburu}, A. and {Accart}, S. and {Aguado}, J.~J. and {Allan}, P.~M. and {Allasia}, W. and {Altavilla}, G. and {{\'A}lvarez}, M.~A. and {Alves}, J. and {Anderson}, R.~I. and {Andrei}, A.~H. and {Anglada Varela}, E. and {Antiche}, E. and {Antoja}, T. and {Ant{\'o}n}, S. and {Arcay}, B. and {Atzei}, A. and {Ayache}, L. and {Bach}, N. and {Baker}, S.~G. and {Balaguer-N{\'u}{\~n}ez}, L. and {Barache}, C. and {Barata}, C. and {Barbier}, A. and {Barblan}, F. and {Baroni}, M. and {Barrado y Navascu{\'e}s}, D. and {Barros}, M. and {Barstow}, M.~A. and {Becciani}, U. and {Bellazzini}, M. and {Bellei}, G. and {Bello Garc{\'\i}a}, A. and {Belokurov}, V. and {Bendjoya}, P. and {Berihuete}, A. and {Bianchi}, L. and {Bienaym{\'e}}, O. and {Billebaud}, F. and {Blagorodnova}, N. and {Blanco-Cuaresma}, S. and {Boch}, T. and {Bombrun}, A. and {Borrachero}, R. and {Bouquillon}, S. and {Bourda}, G. and {Bouy}, H. and {Bragaglia}, A. and {Breddels}, M.~A. and {Brouillet}, N. and {Br{\"u}semeister}, T. and {Bucciarelli}, B. and {Budnik}, F. and {Burgess}, P. and {Burgon}, R. and {Burlacu}, A. and {Busonero}, D. and {Buzzi}, R. and {Caffau}, E. and {Cambras}, J. and {Campbell}, H. and {Cancelliere}, R. and {Cantat-Gaudin}, T. and {Carlucci}, T. and {Carrasco}, J.~M. and {Castellani}, M. and {Charlot}, P. and {Charnas}, J. and {Charvet}, P. and {Chassat}, F. and {Chiavassa}, A. and {Clotet}, M. and {Cocozza}, G. and {Collins}, R.~S. and {Collins}, P. and {Costigan}, G. and {Crifo}, F. and {Cross}, N.~J.~G. and {Crosta}, M. and {Crowley}, C. and {Dafonte}, C. and {Damerdji}, Y. and {Dapergolas}, A. and {David}, P. and {David}, M. and {De Cat}, P. and {de Felice}, F. and {de Laverny}, P. and {De Luise}, F. and {De March}, R. and {de Martino}, D. and {de Souza}, R. and {Debosscher}, J. and {del Pozo}, E. and {Delbo}, M. and {Delgado}, A. and {Delgado}, H.~E. and {di Marco}, F. and {Di Matteo}, P. and {Diakite}, S. and {Distefano}, E. and {Dolding}, C. and {Dos Anjos}, S. and {Drazinos}, P. and {Dur{\'a}n}, J. and {Dzigan}, Y. and {Ecale}, E. and {Edvardsson}, B. and {Enke}, H. and {Erdmann}, M. and {Escolar}, D. and {Espina}, M. and {Evans}, N.~W. and {Eynard Bontemps}, G. and {Fabre}, C. and {Fabrizio}, M. and {Faigler}, S. and {Falc{\~a}o}, A.~J. and {Farr{\`a}s Casas}, M. and {Faye}, F. and {Federici}, L. and {Fedorets}, G. and {Fern{\'a}ndez-Hern{\'a}ndez}, J. and {Fernique}, P. and {Fienga}, A. and {Figueras}, F. and {Filippi}, F. and {Findeisen}, K. and {Fonti}, A. and {Fouesneau}, M. and {Fraile}, E. and {Fraser}, M. and {Fuchs}, J. and {Furnell}, R. and {Gai}, M. and {Galleti}, S. and {Galluccio}, L. and {Garabato}, D. and {Garc{\'\i}a-Sedano}, F. and {Gar{\'e}}, P. and {Garofalo}, A. and {Garralda}, N. and {Gavras}, P. and {Gerssen}, J. and {Geyer}, R. and {Gilmore}, G. and {Girona}, S. and {Giuffrida}, G. and {Gomes}, M. and {Gonz{\'a}lez-Marcos}, A. and {Gonz{\'a}lez-N{\'u}{\~n}ez}, J. and {Gonz{\'a}lez-Vidal}, J.~J. and {Granvik}, M. and {Guerrier}, A. and {Guillout}, P. and {Guiraud}, J. and {G{\'u}rpide}, A. and {Guti{\'e}rrez-S{\'a}nchez}, R. and {Guy}, L.~P. and {Haigron}, R. and {Hatzidimitriou}, D. and {Haywood}, M. and {Heiter}, U. and {Helmi}, A. and {Hobbs}, D. and {Hofmann}, W. and {Holl}, B. and {Holland}, G. and {Hunt}, J.~A.~S. and {Hypki}, A. and {Icardi}, V. and {Irwin}, M. and {Jevardat de Fombelle}, G. and {Jofr{\'e}}, P. and {Jonker}, P.~G. and {Jorissen}, A. and {Julbe}, F. and {Karampelas}, A. and {Kochoska}, A. and {Kohley}, R. and {Kolenberg}, K. and {Kontizas}, E. and {Koposov}, S.~E. and {Kordopatis}, G. and {Koubsky}, P. and {Kowalczyk}, A. and {Krone-Martins}, A. and {Kudryashova}, M. and {Kull}, I. and {Bachchan}, R.~K. and {Lacoste-Seris}, F. and {Lanza}, A.~F. and {Lavigne}, J. -B. and {Le Poncin-Lafitte}, C. and {Lebreton}, Y. and {Lebzelter}, T. and {Leccia}, S. and {Leclerc}, N. and {Lecoeur-Taibi}, I. and {Lemaitre}, V. and {Lenhardt}, H. and {Leroux}, F. and {Liao}, S. and {Licata}, E. and {Lindstr{\o}m}, H.~E.~P. and {Lister}, T.~A. and {Livanou}, E. and {Lobel}, A. and {L{\"o}ffler}, W. and {L{\'o}pez}, M. and {Lopez-Lozano}, A. and {Lorenz}, D. and {Loureiro}, T. and {MacDonald}, I. and {Magalh{\~a}es Fernandes}, T. and {Managau}, S. and {Mann}, R.~G. and {Mantelet}, G. and {Marchal}, O. and {Marchant}, J.~M. and {Marconi}, M. and {Marie}, J. and {Marinoni}, S. and {Marrese}, P.~M. and {Marschalk{\'o}}, G. and {Marshall}, D.~J. and {Mart{\'\i}n-Fleitas}, J.~M. and {Martino}, M. and {Mary}, N. and {Matijevi{\v{c}}}, G. and {Mazeh}, T. and {McMillan}, P.~J. and {Messina}, S. and {Mestre}, A. and {Michalik}, D. and {Millar}, N.~R. and {Miranda}, B.~M.~H. and {Molina}, D. and {Molinaro}, R. and {Molinaro}, M. and {Moln{\'a}r}, L. and {Moniez}, M. and {Montegriffo}, P. and {Monteiro}, D. and {Mor}, R. and {Mora}, A. and {Morbidelli}, R. and {Morel}, T. and {Morgenthaler}, S. and {Morley}, T. and {Morris}, D. and {Mulone}, A.~F. and {Muraveva}, T. and {Musella}, I. and {Narbonne}, J. and {Nelemans}, G. and {Nicastro}, L. and {Noval}, L. and {Ord{\'e}novic}, C. and {Ordieres-Mer{\'e}}, J. and {Osborne}, P. and {Pagani}, C. and {Pagano}, I. and {Pailler}, F. and {Palacin}, H. and {Palaversa}, L. and {Parsons}, P. and {Paulsen}, T. and {Pecoraro}, M. and {Pedrosa}, R. and {Pentik{\"a}inen}, H. and {Pereira}, J. and {Pichon}, B. and {Piersimoni}, A.~M. and {Pineau}, F. -X. and {Plachy}, E. and {Plum}, G. and {Poujoulet}, E. and {Pr{\v{s}}a}, A. and {Pulone}, L. and {Ragaini}, S. and {Rago}, S. and {Rambaux}, N. and {Ramos-Lerate}, M. and {Ranalli}, P. and {Rauw}, G. and {Read}, A. and {Regibo}, S. and {Renk}, F. and {Reyl{\'e}}, C. and {Ribeiro}, R.~A. and {Rimoldini}, L. and {Ripepi}, V. and {Riva}, A. and {Rixon}, G. and {Roelens}, M. and {Romero-G{\'o}mez}, M. and {Rowell}, N. and {Royer}, F. and {Rudolph}, A. and {Ruiz-Dern}, L. and {Sadowski}, G. and {Sagrist{\`a} Sell{\'e}s}, T. and {Sahlmann}, J. and {Salgado}, J. and {Salguero}, E. and {Sarasso}, M. and {Savietto}, H. and {Schnorhk}, A. and {Schultheis}, M. and {Sciacca}, E. and {Segol}, M. and {Segovia}, J.~C. and {Segransan}, D. and {Serpell}, E. and {Shih}, I. -C. and {Smareglia}, R. and {Smart}, R.~L. and {Smith}, C. and {Solano}, E. and {Solitro}, F. and {Sordo}, R. and {Soria Nieto}, S. and {Souchay}, J. and {Spagna}, A. and {Spoto}, F. and {Stampa}, U. and {Steele}, I.~A. and {Steidelm{\"u}ller}, H. and {Stephenson}, C.~A. and {Stoev}, H. and {Suess}, F.~F. and {S{\"u}veges}, M. and {Surdej}, J. and {Szabados}, L. and {Szegedi-Elek}, E. and {Tapiador}, D. and {Taris}, F. and {Tauran}, G. and {Taylor}, M.~B. and {Teixeira}, R. and {Terrett}, D. and {Tingley}, B. and {Trager}, S.~C. and {Turon}, C. and {Ulla}, A. and {Utrilla}, E. and {Valentini}, G. and {van Elteren}, A. and {Van Hemelryck}, E. and {van Leeuwen}, M. and {Varadi}, M. and {Vecchiato}, A. and {Veljanoski}, J. and {Via}, T. and {Vicente}, D. and {Vogt}, S. and {Voss}, H. and {Votruba}, V. and {Voutsinas}, S. and {Walmsley}, G. and {Weiler}, M. and {Weingrill}, K. and {Werner}, D. and {Wevers}, T. and {Whitehead}, G. and {Wyrzykowski}, {\L}. and {Yoldas}, A. and {{\v{Z}}erjal}, M. and {Zucker}, S. and {Zurbach}, C. and {Zwitter}, T. and {Alecu}, A. and {Allen}, M. and {Allende Prieto}, C. and {Amorim}, A. and {Anglada-Escud{\'e}}, G. and {Arsenijevic}, V. and {Azaz}, S. and {Balm}, P. and {Beck}, M. and {Bernstein}, H. -H. and {Bigot}, L. and {Bijaoui}, A. and {Blasco}, C. and {Bonfigli}, M. and {Bono}, G. and {Boudreault}, S. and {Bressan}, A. and {Brown}, S. and {Brunet}, P. -M. and {Bunclark}, P. and {Buonanno}, R. and {Butkevich}, A.~G. and {Carret}, C. and {Carrion}, C. and {Chemin}, L. and {Ch{\'e}reau}, F. and {Corcione}, L. and {Darmigny}, E. and {de Boer}, K.~S. and {de Teodoro}, P. and {de Zeeuw}, P.~T. and {Delle Luche}, C. and {Domingues}, C.~D. and {Dubath}, P. and {Fodor}, F. and {Fr{\'e}zouls}, B. and {Fries}, A. and {Fustes}, D. and {Fyfe}, D. and {Gallardo}, E. and {Gallegos}, J. and {Gardiol}, D. and {Gebran}, M. and {Gomboc}, A. and {G{\'o}mez}, A. and {Grux}, E. and {Gueguen}, A. and {Heyrovsky}, A. and {Hoar}, J. and {Iannicola}, G. and {Isasi Parache}, Y. and {Janotto}, A. -M. and {Joliet}, E. and {Jonckheere}, A. and {Keil}, R. and {Kim}, D. -W. and {Klagyivik}, P. and {Klar}, J. and {Knude}, J. and {Kochukhov}, O. and {Kolka}, I. and {Kos}, J. and {Kutka}, A. and {Lainey}, V. and {LeBouquin}, D. and {Liu}, C. and {Loreggia}, D. and {Makarov}, V.~V. and {Marseille}, M.~G. and {Martayan}, C. and {Martinez-Rubi}, O. and {Massart}, B. and {Meynadier}, F. and {Mignot}, S. and {Munari}, U. and {Nguyen}, A. -T. and {Nordlander}, T. and {Ocvirk}, P. and {O'Flaherty}, K.~S. and {Olias Sanz}, A. and {Ortiz}, P. and {Osorio}, J. and {Oszkiewicz}, D. and {Ouzounis}, A. and {Palmer}, M. and {Park}, P. and {Pasquato}, E. and {Peltzer}, C. and {Peralta}, J. and {P{\'e}turaud}, F. and {Pieniluoma}, T. and {Pigozzi}, E. and {Poels}, J. and {Prat}, G. and {Prod'homme}, T. and {Raison}, F. and {Rebordao}, J.~M. and {Risquez}, D. and {Rocca-Volmerange}, B. and {Rosen}, S. and {Ruiz-Fuertes}, M.~I. and {Russo}, F. and {Sembay}, S. and {Serraller Vizcaino}, I. and {Short}, A. and {Siebert}, A. and {Silva}, H. and {Sinachopoulos}, D. and {Slezak}, E. and {Soffel}, M. and {Sosnowska}, D. and {Strai{\v{z}}ys}, V. and {ter Linden}, M. and {Terrell}, D. and {Theil}, S. and {Tiede}, C. and {Troisi}, L. and {Tsalmantza}, P. and {Tur}, D. and {Vaccari}, M. and {Vachier}, F. and {Valles}, P. and {Van Hamme}, W. and {Veltz}, L. and {Virtanen}, J. and {Wallut}, J. -M. and {Wichmann}, R. and {Wilkinson}, M.~I. and {Ziaeepour}, H. and {Zschocke}, S.},
        title = "{The Gaia mission}",
      journal = {\aap},
         year = 2016,
        month = nov,
       volume = {595},
          eid = {A1},
        pages = {A1},
          doi = {10.1051/0004-6361/201629272},
archivePrefix = {arXiv},
       eprint = {1609.04153},
 primaryClass = {astro-ph.IM},
       adsurl = {https://ui.adsabs.harvard.edu/abs/2016A&A...595A...1G}
}

@ARTICLE{Jablonska2022,
       author = {{Jab{\l}o{\'n}ska}, Maja and {Wyrzykowski}, {\L}ukasz and {Rybicki}, Krzysztof A. and {Kruszy{\'n}ska}, Katarzyna and {Kaczmarek}, Zofia and {Penoyre}, Zephyr},
        title = "{A possible nearby microlensing stellar remnant hiding in Gaia DR3 astrometry}",
      journal = {\aap},
         year = 2022,
        month = oct,
       volume = {666},
          eid = {L16},
        pages = {L16},
          doi = {10.1051/0004-6361/202244656},
archivePrefix = {arXiv},
       eprint = {2206.11342},
 primaryClass = {astro-ph.SR},
       adsurl = {https://ui.adsabs.harvard.edu/abs/2022A&A...666L..16J}
}

@ARTICLE{Fabricius2016,
       author = {{Fabricius}, C. and {Bastian}, U. and {Portell}, J. and {Casta{\~n}eda}, J. and {Davidson}, M. and {Hambly}, N.~C. and {Clotet}, M. and {Biermann}, M. and {Mora}, A. and {Busonero}, D. and et al.},
        title = "{Gaia Data Release 1. Pre-processing and source list creation}",
      journal = {\aap},
         year = 2016,
        month = nov,
       volume = {595},
          eid = {A3},
        pages = {A3},
          doi = {10.1051/0004-6361/201628643},
archivePrefix = {arXiv},
       eprint = {1609.04273},
 primaryClass = {astro-ph.IM},
       adsurl = {https://scixplorer.org/abs/2016A&A...595A...3F}
}

@ARTICLE{Penoyre2022,
       author = {{Penoyre}, Zephyr and {Belokurov}, Vasily and {Evans}, N. Wyn},
        title = "{Astrometric identification of nearby binary stars - I. Predicted astrometric signals}",
      journal = {\mnras},
         year = 2022,
        month = jun,
       volume = {513},
       number = {2},
        pages = {2437-2456},
          doi = {10.1093/mnras/stac959},
archivePrefix = {arXiv},
       eprint = {2111.10380},
 primaryClass = {astro-ph.SR},
       adsurl = {https://scixplorer.org/abs/2022MNRAS.513.2437P}
}

@ARTICLE{Wyrzykowski2020,
       author = {{Wyrzykowski}, {\L}. and {Mr{\'o}z}, P. and {Rybicki}, K.~A. and {Gromadzki}, M. and {Ko{\l}aczkowski}, Z. and {Zieli{\'n}ski}, M. and {Zieli{\'n}ski}, P. and {Britavskiy}, N. and {Gomboc}, A. and {Sokolovsky}, K. and {Hodgkin}, S.~T. and {Abe}, L. and {Aldi}, G.~F. and {AlMannaei}, A. and {Altavilla}, G. and {Al Qasim}, A. and {Anupama}, G.~C. and {Awiphan}, S. and {Bachelet}, E. and {Bak{\i}{\c{s}}}, V. and {Baker}, S. and {Bartlett}, S. and {Bendjoya}, P. and {Benson}, K. and {Bikmaev}, I.~F. and {Birenbaum}, G. and {Blagorodnova}, N. and {Blanco-Cuaresma}, S. and {Boeva}, S. and {Bonanos}, A.~Z. and {Bozza}, V. and {Bramich}, D.~M. and {Bruni}, I. and {Burenin}, R.~A. and {Burgaz}, U. and {Butterley}, T. and {Caines}, H.~E. and {Caton}, D.~B. and {Calchi Novati}, S. and {Carrasco}, J.~M. and {Cassan}, A. and {{\v{C}}epas}, V. and {Cropper}, M. and {Chru{\'s}li{\'n}ska}, M. and {Clementini}, G. and {Clerici}, A. and {Conti}, D. and {Conti}, M. and {Cross}, S. and {Cusano}, F. and {Damljanovic}, G. and {Dapergolas}, A. and {D'Ago}, G. and {de Bruijne}, J.~H.~J. and {Dennefeld}, M. and {Dhillon}, V.~S. and {Dominik}, M. and {Dziedzic}, J. and {Erece}, O. and {Eselevich}, M.~V. and {Esenoglu}, H. and {Eyer}, L. and {Figuera Jaimes}, R. and {Fossey}, S.~J. and {Galeev}, A.~I. and {Grebenev}, S.~A. and {Gupta}, A.~C. and {Gutaev}, A.~G. and {Hallakoun}, N. and {Hamanowicz}, A. and {Han}, C. and {Handzlik}, B. and {Haislip}, J.~B. and {Hanlon}, L. and {Hardy}, L.~K. and {Harrison}, D.~L. and {van Heerden}, H.~J. and {Hoette}, V.~L. and {Horne}, K. and {Hudec}, R. and {Hundertmark}, M. and {Ihanec}, N. and {Irtuganov}, E.~N. and {Itoh}, R. and {Iwanek}, P. and {Jovanovic}, M.~D. and {Janulis}, R. and {Jel{\'\i}nek}, M. and {Jensen}, E. and {Kaczmarek}, Z. and {Katz}, D. and {Khamitov}, I.~M. and {Kilic}, Y. and {Klencki}, J. and {Kolb}, U. and {Kopacki}, G. and {Kouprianov}, V.~V. and {Kruszy{\'n}ska}, K. and {Kurowski}, S. and {Latev}, G. and {Lee}, C. -H. and {Leonini}, S. and {Leto}, G. and {Lewis}, F. and {Li}, Z. and {Liakos}, A. and {Littlefair}, S.~P. and {Lu}, J. and {Manser}, C.~J. and {Mao}, S. and {Maoz}, D. and {Martin-Carrillo}, A. and {Marais}, J.~P. and {Maskoli{\={u}}nas}, M. and {Maund}, J.~R. and {Meintjes}, P.~J. and {Melnikov}, S.~S. and {Ment}, K. and {Miko{\l}ajczyk}, P. and {Morrell}, M. and {Mowlavi}, N. and {Mo{\'z}dzierski}, D. and {Murphy}, D. and {Nazarov}, S. and {Netzel}, H. and {Nesci}, R. and {Ngeow}, C. -C. and {Norton}, A.~J. and {Ofek}, E.~O. and {Pak{\v{s}}tien{\.{e}}}, E. and {Palaversa}, L. and {Pandey}, A. and {Paraskeva}, E. and {Pawlak}, M. and {Penny}, M.~T. and {Penprase}, B.~E. and {Piascik}, A. and {Prieto}, J.~L. and {Qvam}, J.~K.~T. and {Ranc}, C. and {Rebassa-Mansergas}, A. and {Reichart}, D.~E. and {Reig}, P. and {Rhodes}, L. and {Rivet}, J. -P. and {Rixon}, G. and {Roberts}, D. and {Rosi}, P. and {Russell}, D.~M. and {Zanmar Sanchez}, R. and {Scarpetta}, G. and {Seabroke}, G. and {Shappee}, B.~J. and {Schmidt}, R. and {Shvartzvald}, Y. and {Sitek}, M. and {Skowron}, J. and {{\'S}niegowska}, M. and {Snodgrass}, C. and {Soares}, P.~S. and {van Soelen}, B. and {Spetsieri}, Z.~T. and {Stankevi{\v{c}}i{\={u}}t{\.{e}}}, A. and {Steele}, I.~A. and {Street}, R.~A. and {Strobl}, J. and {Strubble}, E. and {Szegedi}, H. and {Tinjaca Ramirez}, L.~M. and {Tomasella}, L. and {Tsapras}, Y. and {Vernet}, D. and {Villanueva}, S. and {Vince}, O. and {Wambsganss}, J. and {van der Westhuizen}, I.~P. and {Wiersema}, K. and {Wium}, D. and {Wilson}, R.~W. and {Yoldas}, A. and {Zhuchkov}, R. Ya. and {Zhukov}, D.~G. and {Zdanavi{\v{c}}ius}, J. and {Zo{\l}a}, S. and {Zubareva}, A.},
        title = "{Full orbital solution for the binary system in the northern Galactic disc microlensing event Gaia16aye}",
      journal = {\aap},
         year = 2020,
        month = jan,
       volume = {633},
          eid = {A98},
        pages = {A98},
          doi = {10.1051/0004-6361/201935097},
archivePrefix = {arXiv},
       eprint = {1901.07281},
 primaryClass = {astro-ph.SR},
       adsurl = {https://ui.adsabs.harvard.edu/abs/2020A&A...633A..98W}
}

@ARTICLE{Kaczmarek2026,
       author = {{Kaczmarek}, Zofia and {Sweeney}, David and {Wyrzykowski}, {\L}ukasz and {Bastian}, Ulrich},
        title = "{Predictions for astrometric microlensing in Gaia}",
      journal = {\aap},
         year = 2026,
        month = oct,
          volume = 714,
          eid = {A374},
        pages = {A374},
          doi = {10.1051/0004-6361/202660070},
archivePrefix = {arXiv},
       eprint = {2609.10705},
 primaryClass = {astro-ph.GA},
       adsurl = {https://ui.adsabs.harvard.edu/abs/2026arXiv260910705K}
}

@ARTICLE{Harrison2026,
       author = {{Harrison}, D.~L. and {Burgess}, P.~W. and {Osborne}, P.~J. and {Teyssier}, D. and {Mora}, A. and {Riello}, M. and {Evans}, D.~W. and {Davidson}, M. and {De Angeli}, F. and {Fabricius}, C. and et al.},
        title = "{Gaia Data Release 4: Source environment analysis}",
      journal = {arXiv e-prints},
         year = 2026,
        month = dec,
          eid = {arXiv:2612.03779},
        pages = {arXiv:2612.03779},
archivePrefix = {arXiv},
       eprint = {2612.03779},
 primaryClass = {astro-ph.IM},
       adsurl = {https://scixplorer.org/abs/2026arXiv261203779H}
}

@ARTICLE{Burrows2025,
       author = {{Burrows}, Adam and {Wang}, Tianshu and {Vartanyan}, David},
        title = "{Channels of Stellar-mass Black Hole Formation}",
      journal = {\apj},
         year = 2025,
        month = jul,
       volume = {987},
       number = {2},
          eid = {164},
        pages = {164},
          doi = {10.3847/1538-4357/addd04},
archivePrefix = {arXiv},
       eprint = {2412.07831},
 primaryClass = {astro-ph.SR},
       adsurl = {https://scixplorer.org/abs/2025ApJ...987..164B}
}

@ARTICLE{Rodriguez2024,
       author = {{Rodriguez}, Antonio C. and {Cendes}, Yvette and {El-Badry}, Kareem and {Berger}, Edo},
        title = "{No X-Rays or Radio from the Nearest Black Holes and Implications for Future Searches}",
      journal = {\pasp},
         year = 2024,
        month = feb,
       volume = {136},
       number = {2},
          eid = {024203},
        pages = {024203},
          doi = {10.1088/1538-3873/ad228e},
archivePrefix = {arXiv},
       eprint = {2311.05685},
 primaryClass = {astro-ph.HE},
       adsurl = {https://scixplorer.org/abs/2024PASP..136b4203R}
}

@ARTICLE{Jonker,
       author = {{Jonker}, Peter G. and {Kaur}, Karamveer and {Stone}, Nicholas and {Torres}, Manuel A.~P.},
        title = "{The Observed Mass Distribution of Galactic Black Hole LMXBs Is Biased against Massive Black Holes}",
      journal = {\apj},
         year = 2021,
        month = nov,
       volume = {921},
       number = {2},
          eid = {131},
        pages = {131},
          doi = {10.3847/1538-4357/ac2839},
archivePrefix = {arXiv},
       eprint = {2104.03596},
 primaryClass = {astro-ph.HE},
       adsurl = {https://scixplorer.org/abs/2021ApJ...921..131J}
}

@article{Mazeh2026, title={Gaia
                    Data Release 4: Dormant black holes discovered in binaries}, ISSN={1432-0746}, url={http://dx.doi.org/10.1051/0004-6361/202662927}, DOI={10.1051/0004-6361/202662927}, journal={\aap}, publisher={EDP Sciences}, author={Mazeh, T. and Panuzzo, P. and Holl, B. and El-Badry, K. and Babusiaux, C. and Bastian, U. and Binnenfeld, A. and Eyer, L. and Jorissen, A. and Shahaf, S. and Rix, H.-W. and Arenou, F. and Bashi, D. and Dsilva, K. and Leclerc, N. and Mahy, L. and Mora, A. and Orenstein, O. and Seabroke, G.M. and Wyrzykowski, Ł. and Brown, A.G.A. and Vallenari, A. and Sahlmann, J. and de Bruijne, J.H.J. and Prusti, T. and Bakker, J. and Barbier, A. and Biermann, M. and Creevey, O.L. and Ducourant, C. and Evans, D.W. and Jordi, C. and Klioner, S.A. and Lammers, U. and Lindegren, L. and Luri, X. and Mignard, F. and Randich, S. and Sartoretti, P. and Smiljanic, R. and Tanga, P. and Teyssier, D. and Walton, N.A. and Aerts, C. and Bailer-Jones, C.A.L. and Cropper, M. and Drimmel, R. and Hutton, A. and Jansen, F. and Katz, D. and Lattanzi, M.G. and Nicolas, C. and Soubiran, C. and Thévenin, F. and van Leeuwen, F. and Andrae, R. and Audard, M. and Blomme, R. and Castañeda, J. and De Angeli, F. and Fabricius, C. and Fouesneau, M. and Frémat, Y. and Galluccio, L. and Guerrier, A. and Heiter, U. and Masana, E. and Messineo, R. and Nienartowicz, K. and Pailler, F. and Roux, W. and Sordo, R. and Gracia-Abril, G. and Portell, J. and Altmann, M. and Benson, K. and Berthier, J. and Burgess, P.W. and Busonero, D. and Busso, G. and Cánovas, H. and Carrasco, J.M. and Carry, B. and Cellino, A. and Cheek, N. and Clementini, G. and Damerdji, Y. and Davidson, M. and de Teodoro, P. and Delchambre, L. and Dell’Oro, A. and Fraile Garcia, E. and Garabato, D. and García-Lario, P. and Garralda Torres, N. and Gavras, P. and Haigron, R. and Hambly, N.C. and Harrison, D.L. and Hatzidimitriou, D. and Hernández, J. and Hodgkin, S.T. and Jamal, S. and Jevardat de Fombelle, G. and Jordan, S. and Krone-Martins, A. and Lanzafame, A.C. and Lobel, A. and Löffler, W. and Lorca, A. and Marchal, O. and Marrese, P.M. and Moitinho, A. and Montegriffo, P. and Muinonen, K. and Nuñez Campos, M. and Oreshina-Slezak, I. and Osborne, P. and Pancino, E. and Pauwels, T. and Recio-Blanco, A. and Riello, M. and Robin, A.C. and Roegiers, T. and Sarro, L.M. and Siopis, C. and Smith, M. and Sozzetti, A. and Utrilla, E. and Weingrill, K. and Zhao, H. and Abbas, U. and Άbrahám, P. and Abreu Aramburu, A. and Ahmed, S. and Akhmetov, V.S. and Alessi, B. and Almeida, D. and Altavilla, G. and Άlvarez, M.A. and Anders, F. and Anderson, R.I. and Anglada Varela, E. and Antoja, T. and Baig, S. and Baines, D. and Baker, S.G. and Balaguer-Núñez, L. and Balog, Z. and Barache, C. and Barbieri, A. and Barstow, M.A. and Bartolomé, S. and Bassilana, J.-L. and Baudeau, N. and Becciani, U. and Beordo, W. and Bernet, M. and Bertolotto, C. and Bertone, S. and Bianchi, L. and Bland-Hawthorn, J. and Boch, T. and Boeche, C. and Boix Duran, F. and Bombrun, A. and Bossini, D. and Bouquillon, S. and Braine, J. and Bramante, L. and Breedt, E. and Brouillet, N. and Bucciarelli, B. and Butkevich, A.G. and Buzzi, R. and Caballero, I. and Cabezas, D. and Caffau, E. and Cancelliere, R. and Cantat-Gaudin, T. and Cantero Mitjans, C. and Capilla Guilarte, D. and Carballo, R. and Carnerero, M.I. and Casamiquela, L. and Casey, A.R. and Cassam-Chenaï, G. and Castellani, M. and Castro-Ginard, A. and Cesare, V. and Chamarthi, S. and Charlot, P. and Chaudet, C. and Chemin, L. and Chiavassa, A. and Chornay, N. and Chosson, D. and Chritin, M. and Cooper, W.J. and Cornez, T. and Couanon, A. and Cowell, S. and Cristi-Cambiaso, N. and Crosta, M. and Crowley, C. and Cruz Reyes, M. and Dafonte, C. and Dal Ponte, M. and David, M. and de Laverny, P. and De March, R. and De Somma, G. and de Souza, R. and de Torres, A. and del Peloso, E.F. and Delbo, M. and Delgado, A. and Delisle, J.-B. and Denglos, L. and Dharmawardena, T.E. and Di Giacomo, F. and Diener, C. and Distefano, E. and Dolding, C. and Dolgakov, I. and Enke, H. and Escribano, J.J. and Esquej, P. and Fabrizio, M. and Faes, S. and Faigler, S. and Fatović, M. and Fedorets, G. and Fernandez Centeno, A. and Fernández-Hernández, J. and Fernique, P. and Fienga, A. and Figueras, F. and Filipello, L. and Fouron, C. and Gai, M. and Gaillard, N. and Galinier, M. and Garcia-Serrano, A. and Garofalo, A. and Gerlach, E. and Geyer, R. and Giacobbe, P. and Gilmore, G. and Girona, S. and Giuffrida, G. and Gomboc, A. and Gomez, A. and González-Núñez, J. and Gosset, E. and Granvik, M. and Gregori Barrera, V. and Grieger, B. and Guerra, R. and Gutiérrez-Sánchez, R. and Halbwachs, J.-L. and Harnqvist, S. and Haywood, M. and Helmi, A. and Hidalgo, S.L. and Hilger, T. and Hobbs, D. and Hottier, C. and Huckle, H.E. and Huijse, P. and Hurtado Moreno, J. and Illingworth, M. and Jiménez-Arranz, Ó. and Juaristi Campillo, J. and Juhasz, T. and Kaczmarek, Z. and Kallimanis, I.N. and Kervella, P. and Khanna, S. and Kordopatis, G. and Korn, A.J. and Kόspál, Ά. and Kostrzewa-Rutkowska, Z. and Kruszyńska, K. and Lainey, V. and Lambert, S. and Lanza, A.F. and Laporte, C. F. P. and Latorre, A. and Le Campion, J.-F. and Lebreton, Y. and Lebzelter, T. and Leccia, S. and Lecoeur-Taibi, I. and Lecoutre, G. and Liao, S. and Liberato, L. and Licata, E. and Lister, T.A. and Liu, Z. and Lόpez-Miralles, J. and Loup, C. and Madarász, M. and Makan, K. and Manche, H. and Manick, R. and Mann, R.G. and Manteiga, M. and Marcellino, C.P. and Marchant, J.M. and Marconi, M. and Marín Pina, D. and Marinoni, S. and Marshall, D.J. and Martín Lozano, J. and Martin Polo, L. and Martín-Fleitas, J.M. and Marton, G. and Mas, C. and Mascarenhas, D. and Masip, A. and Massalkhi, S. and McMillan, P.J. and Meichsner, J. and Merc, J. and Messina, S. and Mészáros, Sz. and Millar, N.R. and Mints, A. and Mohamed, D. and Mohandasan, A. and Molina, D. and Molinaro, R. and Molnár, L. and Monari, G. and Monguiό, M. and Montero, A. and Monti, L. and Moreira, S. and Morris, D. and Mowlavi, N. and Mudimadugula, R. and Muraveva, T. and Murphy, C. and Musella, I. and Nagy, Z. and Nardetto, N. and Navarrete, C. and O’Brien, B. and Ogden, A. and Oliveira, J. and Ordenovic, C. and Ortiz de Landaluce, I. and Pagani, C. and Pagano, I. and Palacios Calatayud, J. and Palaversa, L. and Palicio, P.A. and Pallas-Quintela, L. and Pawlak, M. and Payne-Wardenaar, S. and Pearson, S. and Penttilä, A. and Pérez-Couto, X. and Perina, S. and Phillips, J. and Pinamonti, M. and Pineau, F.-X. and Plachy, E. and Plum, G. and Poggio, E. and Polidoro, A. and Pourbaix, D. and Prša, A. and Pulone, L. and Rainer, M. and Raiteri, C.M. and Ramos, P. and Ramos-Lerate, M. and Ratajczak, M. and Re Fiorentin, P. and Reylé, C. and Rimoldini, L. and Rios Diaz, C. and Ripepi, V. and Riva, A. and Rixon, G. and Robichon, N. and Robin, C. and Romero-Gόmez, M. and Rowell, N. and Ruz Mieres, D. and Rybicki, K.A. and Sadowski, G. and Sáez Núñez, A. and Sagristà Sellés, A. and Sairam, L. and Saiz Santos, J. and Sanchez Gimenez, V. and Sanna, N. and Santana-Ros, T. and Sarasso, M. and Schölch, M. and Schultheis, M. and Sciacca, E. and Ségransan, D. and Semczuk, M. and Serpell, E. and Siebert, A. and Siltala, L. and Slezak, E. and Smart, R.L. and Snaith, O.N. and Solano, E. and Soler-Terricabras, T. and Solitro, F. and Souami, D. and Spoto, F. and Squillante, L.A. and Steele, I.A. and Steidelmüller, H. and Stuhlinger, M. and Szabados, L. and Szilágyi, M. and Taris, F. and Taylor, M.B. and Teixeira, R. and Tepper-Garcia, T. and Thuillot, W. and Tolomei, L. and Tonello, N. and Torra, F. and Torralba Elipe, G. and Trabucchi, M. and Trentin, E. and Tsantaki, M. and Turon, C. and Ulla, A. and Unger, N. and van Leeuwen, M. and Vanel, O. and Vecchiato, A. and Dirk, M. and Vicente, D. and Villar, E. and Voutsinas, S. and Weiler, M. and Wicker, M. and Yoldas, A. and Zorec, J. and Zucker, S. and Župić, A.}, year={2026}, month=Dec }

@ARTICLE{Koshimoto2024,
       author = {{Koshimoto}, Naoki and {Kawanaka}, Norita and {Tsuna}, Daichi},
        title = "{Influence of Black Hole Kick Velocity on Microlensing Distributions}",
      journal = {\apj},
         year = 2024,
        month = sep,
       volume = {973},
       number = {1},
          eid = {5},
        pages = {5},
          doi = {10.3847/1538-4357/ad5feb},
archivePrefix = {arXiv},
       eprint = {2405.07502},
 primaryClass = {astro-ph.GA},
       adsurl = {https://scixplorer.org/abs/2024ApJ...973....5K}
}

@ARTICLE{Kaczmarek2026b,
       author = {{Kaczmarek}, Zofia and {Halasi-Kun}, Abby and {McGill}, Peter and {Perkins}, Scott E. and {Dawson}, William A.},
        title = "{Astrometric microlensing probes of the isolated neutron star population with Roman}",
      journal = {\aap},
         year = 2026,
        month = apr,
        volume = 707,
          eid = {A264},
        pages = {A264},
          doi = {10.1051/0004-6361/202558238},
          }

@ARTICLE{Lam2023,
       author = {{Lam}, Casey Y. and {Lu}, Jessica R.},
        title = "{A Reanalysis of the Isolated Black Hole Candidate OGLE-2011-BLG-0462/MOA-2011-BLG-191}",
      journal = {\apj},
         year = 2023,
        month = oct,
       volume = {955},
       number = {2},
          eid = {116},
        pages = {116},
          doi = {10.3847/1538-4357/aced4a},
archivePrefix = {arXiv},
       eprint = {2308.03302},
 primaryClass = {astro-ph.SR},
       adsurl = {https://scixplorer.org/abs/2023ApJ...955..116L}
}

@ARTICLE{Lam2020,
       author = {{Lam}, Casey Y. and {Lu}, Jessica R. and {Hosek}, Matthew W., Jr. and {Dawson}, William A. and {Golovich}, Nathan R.},
        title = "{PopSyCLE: A New Population Synthesis Code for Compact Object Microlensing Events}",
      journal = {\apj},
         year = 2020,
        month = jan,
       volume = {889},
       number = {1},
          eid = {31},
        pages = {31},
          doi = {10.3847/1538-4357/ab5fd3},
archivePrefix = {arXiv},
       eprint = {1912.04510},
 primaryClass = {astro-ph.SR},
       adsurl = {https://ui.adsabs.harvard.edu/abs/2020ApJ...889...31L}
}

@ARTICLE{popclass,
       author = {{Sallaberry}, Greg and {Kaczmarek}, Zofia and {McGill}, Peter and {Perkins}, Scott and {Dawson}, William and {Begbie}, Caitlin},
        title = "{popclass: A Python Package for Classifying Microlensing Events}",
      journal = {The Journal of Open Source Software},
         year = 2025,
        month = may,
       volume = {10},
       number = {109},
          eid = {7769},
        pages = {7769},
          doi = {10.21105/joss.07769},
archivePrefix = {arXiv},
       eprint = {2410.14076},
 primaryClass = {astro-ph.IM},
       adsurl = {https://scixplorer.org/abs/2025JOSS...10.7769S}
}

@ARTICLE{Mereghetti2025,
       author = {{Mereghetti}, Sandro and {Sidoli}, Lara and {Ponti}, Gabriele and {Treves}, Aldo},
        title = "{Deep Chandra X-ray observation of the isolated black hole OGLE-2011-BLG-0462}",
      journal = {\mnras},
         year = 2025,
        month = jul,
       volume = {541},
       number = {4},
        pages = {3709-3712},
          doi = {10.1093/mnras/staf1211},
archivePrefix = {arXiv},
       eprint = {2507.16359},
 primaryClass = {astro-ph.HE},
       adsurl = {https://scixplorer.org/abs/2025MNRAS.541.3709M}
}

@ARTICLE{OGLEIV,
       author = {{Udalski}, A. and {Szyma{\'n}ski}, M.~K. and {Szyma{\'n}ski}, G.},
        title = "{OGLE-IV: Fourth Phase of the Optical Gravitational Lensing Experiment}",
      journal = {\actaa},
         year = 2015,
        month = mar,
       volume = {65},
       number = {1},
        pages = {1-38},
          doi = {10.48550/arXiv.1504.05966},
archivePrefix = {arXiv},
       eprint = {1504.05966},
 primaryClass = {astro-ph.SR},
       adsurl = {https://scixplorer.org/abs/2015AcA....65....1U}
}

@ARTICLE{Wyrzykowski2006,
       author = {{Wyrzykowski}, L. and {Udalski}, A. and {Mao}, S. and {Kubiak}, M. and {Szymanski}, M.~K. and {Pietrzynski}, G. and {Soszynski}, I. and {Szewczyk}, O.},
        title = "{The Optical Gravitational Lensing Experiment. Variable Baseline Microlensing Events in the Galactic Bulge.}",
      journal = {\actaa},
         year = 2006,
        month = jun,
       volume = {56},
        pages = {145-169},
          doi = {10.48550/arXiv.astro-ph/0607134},
archivePrefix = {arXiv},
       eprint = {astro-ph/0607134},
 primaryClass = {astro-ph},
       adsurl = {https://scixplorer.org/abs/2006AcA....56..145W}
}

@ARTICLE{Pucek2026,
      title={Photometry-constrained fitting of astrometric microlensing: Parameter and lens property recovery in Gaia DR4 simulations}, 
      author={{Pucek}, A. J. and {Kaczmarek}, Z. and {Wyrzykowski}, {\L}. and {Wicker}, M. and {Kruszyńska}, K. and {Rybicki}, K. A.},
      year={2026},
      eprint={2611.40017},
      eid = {arXiv:2611.40017},
      pages = {arXiv:2611.40017},
      archivePrefix={arXiv},
      journal = {arXiv e-prints},
      primaryClass={astro-ph.IM},
      url={https://arxiv.org/abs/2611.40017}, 
      doi={10.48550/arXiv.2611.40017}
}

@ARTICLE{Lam2022b,
       author = {{Lam}, Casey Y. and {Lu}, Jessica R. and {Udalski}, Andrzej and {Bond}, Ian and {Bennett}, David P. and {Skowron}, Jan and {Mr{\'o}z}, Przemek and {Poleski}, Radek and {Sumi}, Takahiro and {Szyma{\'n}ski}, Micha{\l} K. and et al.},
        title = "{Supplement: ``An Isolated Mass-gap Black Hole or Neutron Star Detected with Astrometric Microlensing'' (2022, ApJL, 933, L23)}",
      journal = {\apjs},
         year = 2022,
        month = jun,
       volume = {260},
       number = {2},
          eid = {55},
        pages = {55},
          doi = {10.3847/1538-4365/ac7441},
       adsurl = {https://scixplorer.org/abs/2022ApJS..260...55L}
}

@ARTICLE{McClintock1986,
       author = {{McClintock}, J.~E. and {Remillard}, R.~A.},
        title = "{The Black Hole Binary A0620-00}",
      journal = {\apj},
         year = 1986,
        month = sep,
       volume = {308},
        pages = {110},
          doi = {10.1086/164482},
       adsurl = {https://ui.adsabs.harvard.edu/abs/1986ApJ...308..110M}
}

@ARTICLE{Corral2016,
       author = {{Corral-Santana}, J.~M. and {Casares}, J. and {Mu{\~n}oz-Darias}, T. and {Bauer}, F.~E. and {Mart{\'\i}nez-Pais}, I.~G. and {Russell}, D.~M.},
        title = "{BlackCAT: A catalogue of stellar-mass black holes in X-ray transients}",
      journal = {\aap},
         year = 2016,
        month = mar,
       volume = {587},
          eid = {A61},
        pages = {A61},
          doi = {10.1051/0004-6361/201527130},
archivePrefix = {arXiv},
       eprint = {1510.08869},
 primaryClass = {astro-ph.HE},
       adsurl = {https://ui.adsabs.harvard.edu/abs/2016A&A...587A..61C}
}

@ARTICLE{GaiaBH2,
       author = {{El-Badry}, Kareem and {Rix}, Hans-Walter and {Cendes}, Yvette and {Rodriguez}, Antonio C. and {Conroy}, Charlie and {Quataert}, Eliot and {Hawkins}, Keith and {Zari}, Eleonora and {Hobson}, Melissa and {Breivik}, Katelyn and {Rau}, Arne and {Berger}, Edo and {Shahaf}, Sahar and {Seeburger}, Rhys and {Burdge}, Kevin B. and {Latham}, David W. and {Buchhave}, Lars A. and {Bieryla}, Allyson and {Bashi}, Dolev and {Mazeh}, Tsevi and {Faigler}, Simchon},
        title = "{A red giant orbiting a black hole}",
      journal = {\mnras},
         year = 2023,
        month = may,
       volume = {521},
       number = {3},
        pages = {4323-4348},
          doi = {10.1093/mnras/stad799},
archivePrefix = {arXiv},
       eprint = {2302.07880},
 primaryClass = {astro-ph.SR},
       adsurl = {https://ui.adsabs.harvard.edu/abs/2023MNRAS.521.4323E}
}

@ARTICLE{GaiaBH1,
       author = {{El-Badry}, Kareem and {Rix}, Hans-Walter and {Quataert}, Eliot and {Howard}, Andrew W. and {Isaacson}, Howard and {Fuller}, Jim and {Hawkins}, Keith and {Breivik}, Katelyn and {Wong}, Kaze W.~K. and {Rodriguez}, Antonio C. and {Conroy}, Charlie and {Shahaf}, Sahar and {Mazeh}, Tsevi and {Arenou}, Fr{\'e}d{\'e}ric and {Burdge}, Kevin B. and {Bashi}, Dolev and {Faigler}, Simchon and {Weisz}, Daniel R. and {Seeburger}, Rhys and {Almada Monter}, Silvia and {Wojno}, Jennifer},
        title = "{A Sun-like star orbiting a black hole}",
      journal = {\mnras},
         year = 2023,
        month = jan,
       volume = {518},
       number = {1},
        pages = {1057-1085},
          doi = {10.1093/mnras/stac3140},
archivePrefix = {arXiv},
       eprint = {2209.06833},
 primaryClass = {astro-ph.SR},
       adsurl = {https://ui.adsabs.harvard.edu/abs/2023MNRAS.518.1057E}
}

@ARTICLE{Timmes1996,
       author = {{Timmes}, F.~X. and {Woosley}, S.~E. and {Weaver}, Thomas A.},
        title = "{The Neutron Star and Black Hole Initial Mass Function}",
      journal = {\apj},
         year = 1996,
        month = feb,
       volume = {457},
        pages = {834},
          doi = {10.1086/176778},
archivePrefix = {arXiv},
       eprint = {astro-ph/9510136},
 primaryClass = {astro-ph},
       adsurl = {https://ui.adsabs.harvard.edu/abs/1996ApJ...457..834T}
}

@ARTICLE{Samland1998,
       author = {{Samland}, M.},
        title = "{Modeling the Evolution of Disk Galaxies. II. Yields of Massive Stars}",
      journal = {\apj},
         year = 1998,
        month = mar,
       volume = {496},
       number = {1},
        pages = {155-171},
          doi = {10.1086/305368},
       adsurl = {https://ui.adsabs.harvard.edu/abs/1998ApJ...496..155S}
}

@ARTICLE{AgKa2002,
       author = {{Agol}, Eric and {Kamionkowski}, Marc},
        title = "{X-rays from isolated black holes in the Milky Way}",
      journal = {\mnras},
         year = 2002,
        month = aug,
       volume = {334},
       number = {3},
        pages = {553-562},
          doi = {10.1046/j.1365-8711.2002.05523.x},
archivePrefix = {arXiv},
       eprint = {astro-ph/0109539},
 primaryClass = {astro-ph},
       adsurl = {https://ui.adsabs.harvard.edu/abs/2002MNRAS.334..553A}
}

@ARTICLE{Olejak2020,
       author = {{Olejak}, A. and {Belczynski}, K. and {Bulik}, T. and {Sobolewska}, M.},
        title = "{Synthetic catalog of black holes in the Milky Way}",
      journal = {\aap},
         year = 2020,
        month = jun,
       volume = {638},
          eid = {A94},
        pages = {A94},
          doi = {10.1051/0004-6361/201936557},
archivePrefix = {arXiv},
       eprint = {1908.08775},
 primaryClass = {astro-ph.SR},
       adsurl = {https://ui.adsabs.harvard.edu/abs/2020A&A...638A..94O}
}

@ARTICLE{Renzo2019,
       author = {{Renzo}, M. and {Zapartas}, E. and {de Mink}, S.~E. and {G{\"o}tberg}, Y. and {Justham}, S. and {Farmer}, R.~J. and {Izzard}, R.~G. and {Toonen}, S. and {Sana}, H.},
        title = "{Massive runaway and walkaway stars. A study of the kinematical imprints of the physical processes governing the evolution and explosion of their binary progenitors}",
      journal = {\aap},
         year = 2019,
        month = apr,
       volume = {624},
          eid = {A66},
        pages = {A66},
          doi = {10.1051/0004-6361/201833297},
archivePrefix = {arXiv},
       eprint = {1804.09164},
 primaryClass = {astro-ph.SR},
       adsurl = {https://ui.adsabs.harvard.edu/abs/2019A&A...624A..66R}
}

@ARTICLE{Kochanek2021,
       author = {{Kochanek}, C.~S.},
        title = "{Supernovae producing unbound binaries and triples}",
      journal = {\mnras},
         year = 2021,
        month = nov,
       volume = {507},
       number = {4},
        pages = {5832-5846},
          doi = {10.1093/mnras/stab2483},
archivePrefix = {arXiv},
       eprint = {2107.13559},
 primaryClass = {astro-ph.SR},
       adsurl = {https://ui.adsabs.harvard.edu/abs/2021MNRAS.507.5832K}
}

@ARTICLE{Wagg2026,
       author = {{Wagg}, Tom and {Breivik}, Katelyn and {Price-Whelan}, Adrian M. and {Renzo}, Mathieu and {Dalcanton}, Julianne J. and {Abrams}, Natasha S.},
        title = "{Charting the Galactic Underworld I: Comprehensive simulations of the kinematics, rates, and demographics of Milky Way black holes}",
      journal = {arXiv e-prints},
         year = 2026,
        month = jul,
          eid = {arXiv:2607.22814},
        pages = {arXiv:2607.22814},
          doi = {10.48550/arXiv.2607.22814},
archivePrefix = {arXiv},
       eprint = {2607.22814},
 primaryClass = {astro-ph.GA},
       adsurl = {https://scixplorer.org/abs/2026arXiv260722814W}
}

@ARTICLE{LIGO2025,
       author = {{Abac}, A.~G. and {Abouelfettouh}, I. and {Acernese}, F. and {Ackley}, K. and {Adamcewicz}, C. and {Adhicary}, S. and {Adhikari}, D. and {Adhikari}, N. and {Adhikari}, R.~X. and {Adkins}, V.~K. and {Afroz}, S. and {Agapito}, A. and {Agarwal}, D. and {Agathos}, M. and {Aggarwal}, N. and {Aggarwal}, S. and {Aguiar}, O.~D. and {Ahrend}, I.-L. and {Aiello}, L. and {Ain}, A. and {Ajith}, P. and {Akcay}, S. and {Akutsu}, T. and {Albanesi}, S. and {Ali}, W. and {Al-Kershi}, S. and {All{\'e}n{\'e}}, C. and {Allocca}, A. and {Al-Shammari}, S. and {Altin}, P.~A. and {Alvarez-Lopez}, S. and {Amar}, W. and {Amarasinghe}, O. and {Amato}, A. and {Amicucci}, F. and {Amra}, C. and {Ananyeva}, A. and {Anderson}, S.~B. and {Anderson}, W.~G. and {Andia}, M. and {Ando}, M. and {Andr{\'e}s-Carcasona}, M. and {Andri{\'c}}, T. and {Anglin}, J. and {Ansoldi}, S. and {Antelis}, J.~M. and {Antier}, S. and {Aoumi}, M. and {Appavuravther}, E.~Z. and {Appert}, S. and {Apple}, S.~K. and {Arai}, K. and {Araya}, A. and {Araya}, M.~C. and {Arca Sedda}, M. and {Areeda}, J.~S. and {Aritomi}, N. and {Armato}, F. and {Armstrong}, S. and {Arnaud}, N. and {Arogeti}, M. and {Aronson}, S.~M. and {Arun}, K.~G. and {Ashton}, G. and {Aso}, Y. and {Asprea}, L. and {Assiduo}, M. and {Assis de Souza Melo}, S. and {Aston}, S.~M. and {Astone}, P. and {Attadio}, F. and {Aubin}, F. and {Aultoneal}, K. and {Avallone}, G. and {Avila}, E.~A. and {Babak}, S. and {Badger}, C. and {Bae}, S. and {Bagnasco}, S. and {Baiotti}, L. and {Bajpai}, R. and {Baka}, T. and {Baker}, A.~M. and {Baker}, K.~A. and {Baker}, T. and {Baldi}, G. and {Baldicchi}, N. and {Ball}, M. and {Ballardin}, G. and {Ballmer}, S.~W. and {Banagiri}, S. and {Banerjee}, B. and {Bankar}, D. and {Baptiste}, T.~M. and {Baral}, P. and {Baratti}, M. and {Barayoga}, J.~C. and {Barish}, B.~C. and {Barker}, D. and {Barman}, N. and {Barneo}, P. and {Barone}, F. and {Barr}, B. and {Barsotti}, L. and {Barsuglia}, M. and {Barta}, D. and {Bartoletti}, A.~M. and {Barton}, M.~A. and {Bartos}, I. and {Basalaev}, A. and {Bassiri}, R. and {Basti}, A. and {Bawaj}, M. and {Baxi}, P. and {Bayley}, J.~C. and {Baylor}, A.~C. and {Baynard}, II, P.~A. and {Bazzan}, M. and {Bedakihale}, V.~M. and {Beirnaert}, F. and {Bejger}, M. and {Belardinelli}, D. and {Bell}, A.~S. and {Bellie}, D.~S. and {Bellizzi}, L. and {Benoit}, W. and {Bentara}, I. and {Bentley}, J.~D. and {Ben Yaala}, M. and {Bera}, S. and {Bergamin}, F. and {Berger}, B.~K. and {Bernuzzi}, S. and {Beroiz}, M. and {Berry}, C.~P.~L. and {Bersanetti}, D. and {Bertheas}, T. and {Bertolini}, A. and {Betzwieser}, J. and {Beveridge}, D. and {Bevilacqua}, G. and {Bevins}, N. and {Bhandare}, R. and {Bhat}, S.~A. and {Bhatt}, R. and {Bhattacharjee}, D. and {Bhattacharyya}, S. and {Bhaumik}, S. and {Biancalana}, V. and {Bianchi}, A. and {Bilenko}, I.~A. and {Billingsley}, G. and {Binetti}, A. and {Bini}, S. and {Binu}, C. and {Biot}, S. and {Birnholtz}, O. and {Biscoveanu}, S. and {Bisht}, A. and {Bitossi}, M. and {Bizouard}, M.-A. and {Blaber}, S. and {Blackburn}, J.~K. and {Blagg}, L.~A. and {Blair}, C.~D. and {Blair}, D.~G. and {Bode}, N. and {Boettner}, N. and {Boileau}, G. and {Boldrini}, M. and {Bolingbroke}, G.~N. and {Bolliand}, A. and {Bonavena}, L.~D. and {Bondarescu}, R. and {Bondu}, F. and {Bonilla}, E. and {Bonilla}, M.~S. and {Bonino}, A. and {Bonnand}, R. and {Borchers}, A. and {Boschi}, V. and {Bose}, S. and {Bossilkov}, V. and {Bothra}, Y. and {Boudon}, A. and {Bourg}, L. and {Boyle}, M. and {Bozzi}, A. and {Bradaschia}, C. and {Brady}, P.~R. and {Branch}, A. and {Branchesi}, M. and {Braun}, I. and {Briant}, T. and {Brillet}, A. and {Brinkmann}, M. and {Brockill}, P. and {Brockmueller}, E. and {Brooks}, A.~F. and {Brown}, B.~C.},
        title = "{GWTC-4.0: Updating the Gravitational-wave Transient Catalog with Observations from the First Part of the Fourth LIGO─Virgo─KAGRA Observing Run}",
      journal = {\apjl},
         year = 2026,
        month = jun,
       volume = {1004},
       number = {2},
          eid = {L22},
        pages = {L22},
          doi = {10.3847/2041-8213/ae2c74},
       adsurl = {https://ui.adsabs.harvard.edu/abs/2026ApJ..1004L..22A}
}

@ARTICLE{LIGO2026,
       author = {{The LIGO Scientific Collaboration} and {the Virgo Collaboration} and {the KAGRA Collaboration} and {Abac}, A.~G. and {Abe}, A. and {Abouelfettouh}, I. and {Acernese}, F. and {Ackley}, K. and {Adam}, A. and {Adhicary}, S. and {Adhikari}, D. and {Adhikari}, R.~X. and {Adkins}, V.~K. and {Afroz}, S. and {Agapito}, A. and {Agarwal}, D. and {Agathos}, M. and {Aggarwal}, N. and {Aggarwal}, S. and {Aguiar}, O.~D. and {Ahrend}, I.-L. and {Aiello}, L. and {Ain}, A. and {Ajith}, P. and {Akutsu}, T. and {Albers}, L. and {Ali}, W. and {Al-Kershi}, S. and {Allene}, C. and {Allocca}, A. and {Al-Shammari}, S. and {Alvarez}, J.~A. and {Alvarez-Lopez}, S. and {Amar}, W. and {Amarasinghe}, O. and {Amato}, A. and {Amicucci}, F. and {Amra}, C. and {Anand}, A.~B. and {Anand}, C. and {Ananyeva}, A. and {Anderson}, S.~B. and {Anderson}, W.~G. and {Andia}, M. and {Ando}, M. and {Andrade-Oliveira}, F. and {Andr{\'e}s-Carcasona}, M. and {Andrey}, J.~L. and {Andri{\'c}}, T. and {Anglin}, J. and {Anna}, J. and {Antelis}, J.~M. and {Antier}, S. and {Aoki}, T. and {Aoumi}, M. and {Appavuravther}, E.~Z. and {Appelt}, E.~A. and {Appert}, S. and {Apple}, S.~K. and {Arai}, K. and {Araya}, A. and {Araya}, M.~C. and {Arca Sedda}, M. and {Arciprete}, F. and {Areeda}, J.~S. and {Aritomi}, N. and {Armato}, F. and {Armstrong}, S. and {Arnaud}, N. and {Arogeti}, M. and {Aronson}, S.~M. and {Ashton}, G. and {Aso}, Y. and {Asprea}, L. and {Assiduo}, M. and {Assis de Souza Melo}, S. and {Aston}, S.~M. and {Astone}, P. and {Aswathi}, P.~S. and {Attadio}, F. and {Aubin}, F. and {AultONeal}, K. and {Avallone}, G. and {Avdeev}, N. and {Avila}, E.~A. and {Babak}, S. and {Badger}, C. and {Bae}, S. and {Bagnasco}, S. and {Baimukhametova}, S. and {Baiotti}, L. and {Baka}, T. and {Baker}, K.~A. and {Baker}, T. and {Balbi}, G. and {Baldi}, G. and {Baldicchi}, N. and {Ball}, M. and {Ballardin}, G. and {Ballelli}, M. and {Ballmer}, S.~W. and {Banagiri}, S. and {Banerjee}, B. and {Bankar}, D. and {Baptiste}, T.~M. and {Baral}, P. and {Baratti}, M. and {Barayoga}, J.~C. and {Baric}, K. and {Barish}, B.~C. and {Barker}, D. and {Barman}, N. and {Barone}, F. and {Barr}, B. and {Barrios}, M. and {Barsotti}, L. and {Barsuglia}, M. and {Barta}, D. and {Barton}, M.~A. and {Bartos}, I. and {Basalaev}, A. and {Bassiri}, R. and {Basti}, A. and {Bawaj}, M. and {Bayley}, J.~C. and {Baylor}, A.~C. and {Baynard}, II, P.~A. and {Bazzan}, M. and {Bedakihale}, V.~M. and {Beirnaert}, F. and {Bejger}, M. and {Bell}, A.~S. and {Bellani}, C. and {Bellie}, D.~S. and {Beltran-Martinez}, D. and {Benedetti}, E. and {Benoit}, W. and {Bentara}, I. and {Ben Yaala}, M. and {Bera}, S. and {Bergamin}, F. and {Berger}, B.~K. and {Beroiz}, M. and {Berry}, C.~P.~L. and {Berry}, I. and {Bersanetti}, D. and {Bertheas}, T. and {Bertolini}, A. and {Betzwieser}, J. and {Beveridge}, D. and {Bevins}, N. and {Bezerra-Sobrinho}, J. and {Bhandare}, R. and {Bhatt}, R. and {Bhattacharjee}, A. and {Bhattacharjee}, D. and {Bhattacharyya}, S. and {Bhaumik}, S. and {Biancalana}, V. and {Bianchi}, F. and {Bilenko}, I.~A. and {Bilicki}, M. and {Billingsley}, G. and {Binetti}, A. and {Bini}, S. and {Biot}, S. and {Birnholtz}, O. and {Biscoveanu}, S. and {Bisht}, A. and {Bitossi}, M. and {Bizouard}, M.-A. and {Blaber}, S. and {Blackburn}, J.~K. and {Blagg}, L.~A. and {Blair}, C.~D. and {Blair}, D.~G. and {Bloch}, M. and {Bode}, N. and {Boettner}, N. and {Bogdan}, P. and {Boileau}, G. and {Boldrini}, M. and {Bolingbroke}, G.~N. and {Bonavena}, L.~D. and {Bonhomme}, V.~A. and {Bonilla}, E. and {Bonilla}, M.~S. and {Bonino}, A. and {Bonnand}, R. and {Borchers}, A. and {Borghi}, N. and {Boschi}, V. and {Bose}, S. and {Bossilkov}, V. and {Bothra}, Y. and {Boudon}, A. and {Boybeyi}, T.~D. and {Boyle}, M. and {Bozzi}, A. and {Bradaschia}, C.},
        title = "{GWTC-5.0: Observations from the Second Part of the Fourth LIGO-Virgo-KAGRA Observing Run and Updates to the Gravitational-Wave Transient Catalog}",
      journal = {arXiv e-prints},
         year = 2026,
        month = may,
          eid = {arXiv:2605.27225},
        pages = {arXiv:2605.27225},
          doi = {10.48550/arXiv.2605.27225},
archivePrefix = {arXiv},
       eprint = {2605.27225},
 primaryClass = {gr-qc},
       adsurl = {https://ui.adsabs.harvard.edu/abs/2026arXiv260527225T}
}

@ARTICLE{Rose2022,
       author = {{Rose}, Sam and {Lam}, Casey Y. and {Lu}, Jessica R. and {Medford}, Michael and {Hosek}, Matthew W. and {Abrams}, Natasha S. and {Ramey}, Emily and {Vasylyev}, Sergiy S.},
        title = "{The Impact of Initial-Final Mass Relations on Black Hole Microlensing}",
      journal = {\apj},
         year = 2022,
        month = dec,
       volume = {941},
       number = {2},
          eid = {116},
        pages = {116},
          doi = {10.3847/1538-4357/aca09d},
archivePrefix = {arXiv},
       eprint = {2211.04471},
 primaryClass = {astro-ph.HE},
       adsurl = {https://ui.adsabs.harvard.edu/abs/2022ApJ...941..116R}
}

@ARTICLE{Raithel2018,
       author = {{Raithel}, Carolyn A. and {Sukhbold}, Tuguldur and {{\"O}zel}, Feryal},
        title = "{Confronting Models of Massive Star Evolution and Explosions with Remnant Mass Measurements}",
      journal = {\apj},
         year = 2018,
        month = mar,
       volume = {856},
       number = {1},
          eid = {35},
        pages = {35},
          doi = {10.3847/1538-4357/aab09b},
archivePrefix = {arXiv},
       eprint = {1712.00021},
 primaryClass = {astro-ph.HE},
       adsurl = {https://ui.adsabs.harvard.edu/abs/2018ApJ...856...35R}
}

@ARTICLE{Bailyn1998,
       author = {{Bailyn}, Charles D. and {Jain}, Raj K. and {Coppi}, Paolo and {Orosz}, Jerome A.},
        title = "{The Mass Distribution of Stellar Black Holes}",
      journal = {\apj},
         year = 1998,
        month = may,
       volume = {499},
       number = {1},
        pages = {367-374},
          doi = {10.1086/305614},
archivePrefix = {arXiv},
       eprint = {astro-ph/9708032},
 primaryClass = {astro-ph},
       adsurl = {https://ui.adsabs.harvard.edu/abs/1998ApJ...499..367B}
}

@ARTICLE{WyrzykowskiMandel2020,
       author = {{Wyrzykowski}, {\L}ukasz and {Mandel}, Ilya},
        title = "{Constraining the masses of microlensing black holes and the mass gap with Gaia DR2}",
      journal = {\aap},
         year = 2020,
        month = apr,
       volume = {636},
          eid = {A20},
        pages = {A20},
          doi = {10.1051/0004-6361/201935842},
archivePrefix = {arXiv},
       eprint = {1904.07789},
 primaryClass = {astro-ph.SR},
       adsurl = {https://ui.adsabs.harvard.edu/abs/2020A&A...636A..20W}
}

@ARTICLE{Gunn1970,
       author = {{Gunn}, J.~E. and {Ostriker}, J.~P.},
        title = "{On the Nature of Pulsars. III. Analysis of Observations}",
      journal = {\apj},
         year = 1970,
        month = jun,
       volume = {160},
        pages = {979},
          doi = {10.1086/150487},
       adsurl = {https://ui.adsabs.harvard.edu/abs/1970ApJ...160..979G}
}

@ARTICLE{Igoshev2021,
       author = {{Igoshev}, Andrei P. and {Chruślińska}, Martyna and {Dorozsmai}, Andris and {Toonen}, Silvia},
        title = "{Combined analysis of neutron star natal kicks using proper motions and parallax measurements for radio pulsars and Be X-ray binaries}",
      journal = {\mnras},
         year = 2021,
        month = dec,
       volume = {508},
       number = {3},
        pages = {3345-3364},
          doi = {10.1093/mnras/stab2734},
archivePrefix = {arXiv},
       eprint = {2109.10362},
 primaryClass = {astro-ph.HE},
       adsurl = {https://ui.adsabs.harvard.edu/abs/2021MNRAS.508.3345I}
}

@ARTICLE{ODoherty2023,
       author = {{O'Doherty}, Tyrone N. and {Bahramian}, Arash and {Miller-Jones}, James C.~A. and {Goodwin}, Adelle J. and {Mandel}, Ilya and {Willcox}, Reinhold and {Atri}, Pikky and {Strader}, Jay},
        title = "{An observationally derived kick distribution for neutron stars in binary systems}",
      journal = {\mnras},
         year = 2023,
        month = may,
       volume = {521},
       number = {2},
        pages = {2504-2524},
          doi = {10.1093/mnras/stad680},
archivePrefix = {arXiv},
       eprint = {2303.01059},
 primaryClass = {astro-ph.HE},
       adsurl = {https://ui.adsabs.harvard.edu/abs/2023MNRAS.521.2504O}
}

@ARTICLE{Popov2025,
       author = {{Popov}, Sergei and {M{\"u}ller}, Bernhard and {Mandel}, Ilya},
        title = "{Natal kicks of compact objects}",
      journal = {\nar},
         year = 2025,
        month = dec,
       volume = {101},
          eid = {101734},
        pages = {101734},
          doi = {10.1016/j.newar.2025.101734},
archivePrefix = {arXiv},
       eprint = {2509.01430},
 primaryClass = {astro-ph.HE},
       adsurl = {https://ui.adsabs.harvard.edu/abs/2025NewAR.10101734P}
}

@ARTICLE{Mamajek,
       author = {{Pecaut}, Mark J. and {Mamajek}, Eric E.},
        title = "{Intrinsic Colors, Temperatures, and Bolometric Corrections of Pre-main-sequence Stars}",
      journal = {\apjs},
         year = 2013,
        month = sep,
       volume = {208},
       number = {1},
          eid = {9},
        pages = {9},
          doi = {10.1088/0067-0049/208/1/9},
archivePrefix = {arXiv},
       eprint = {1307.2657},
 primaryClass = {astro-ph.SR},
       adsurl = {https://scixplorer.org/abs/2013ApJS..208....9P}
}

@ARTICLE{Howil2025,
       author = {{Howil}, K. and {Wyrzykowski}, {\L}. and {Kruszy{\'n}ska}, K. and {Zieli{\'n}ski}, P. and {Bachelet}, E. and {Gromadzki}, M. and {Miko{\l}ajczyk}, P.~J. and {Kotysz}, K. and {Jab{\l}o{\'n}ska}, M. and {Kaczmarek}, Z. and et al.},
        title = "{Uncovering the invisible: A study of Gaia18ajz, a candidate black hole revealed by microlensing}",
      journal = {\aap},
         year = 2025,
        month = feb,
       volume = {694},
          eid = {A94},
        pages = {A94},
          doi = {10.1051/0004-6361/202451046},
archivePrefix = {arXiv},
       eprint = {2403.09006},
 primaryClass = {astro-ph.GA},
       adsurl = {https://scixplorer.org/abs/2025A&A...694A..94H}
}

@ARTICLE{Hobbs2005,
       author = {{Hobbs}, G. and {Lorimer}, D.~R. and {Lyne}, A.~G. and {Kramer}, M.},
        title = "{A statistical study of 233 pulsar proper motions}",
      journal = {\mnras},
         year = 2005,
        month = jul,
       volume = {360},
       number = {3},
        pages = {974-992},
          doi = {10.1111/j.1365-2966.2005.09087.x},
archivePrefix = {arXiv},
       eprint = {astro-ph/0504584},
 primaryClass = {astro-ph},
       adsurl = {https://ui.adsabs.harvard.edu/abs/2005MNRAS.360..974H}
}

@ARTICLE{ElBadry2024,
       author = {{El-Badry}, Kareem and {Rix}, Hans-Walter and {Latham}, David W. and {Shahaf}, Sahar and {Mazeh}, Tsevi and {Bieryla}, Allyson and {Buchhave}, Lars A. and {Andrae}, Ren{\'e} and {Yamaguchi}, Natsuko and {Isaacson}, Howard and {Howard}, Andrew W. and {Savino}, Alessandro and {Ilyin}, Ilya V.},
        title = "{A population of neutron star candidates in wide orbits from Gaia astrometry}",
      journal = {The Open Journal of Astrophysics},
         year = 2024,
        month = jul,
       volume = {7},
          eid = {58},
        pages = {58},
          doi = {10.33232/001c.121261},
archivePrefix = {arXiv},
       eprint = {2405.00089},
 primaryClass = {astro-ph.SR},
       adsurl = {https://ui.adsabs.harvard.edu/abs/2024OJAp....7E..58E}
}

@ARTICLE{Kreidberg2012,
       author = {{Kreidberg}, Laura and {Bailyn}, Charles D. and {Farr}, Will M. and {Kalogera}, Vicky},
        title = "{Mass Measurements of Black Holes in X-Ray Transients: Is There a Mass Gap?}",
      journal = {\apj},
         year = 2012,
        month = sep,
       volume = {757},
       number = {1},
          eid = {36},
        pages = {36},
          doi = {10.1088/0004-637X/757/1/36},
archivePrefix = {arXiv},
       eprint = {1205.1805},
 primaryClass = {astro-ph.HE},
       adsurl = {https://ui.adsabs.harvard.edu/abs/2012ApJ...757...36K}
}

@ARTICLE{Fryer2012,
       author = {{Fryer}, Chris L. and {Belczyński}, Krzysztof and {Wiktorowicz}, Grzegorz and {Dominik}, Michal and {Kalogera}, Vicky and {Holz}, Daniel E.},
        title = "{Compact Remnant Mass Function: Dependence on the Explosion Mechanism and Metallicity}",
      journal = {\apj},
         year = 2012,
        month = apr,
       volume = {749},
       number = {1},
          eid = {91},
        pages = {91},
          doi = {10.1088/0004-637X/749/1/91},
archivePrefix = {arXiv},
       eprint = {1110.1726},
 primaryClass = {astro-ph.SR},
       adsurl = {https://ui.adsabs.harvard.edu/abs/2012ApJ...749...91F}
}

@ARTICLE{Weisberg2010,
       author = {{Weisberg}, J.~M. and {Nice}, D.~J. and {Taylor}, J.~H.},
        title = "{Timing Measurements of the Relativistic Binary Pulsar PSR B1913+16}",
      journal = {\apj},
         year = 2010,
        month = oct,
       volume = {722},
       number = {2},
        pages = {1030-1034},
          doi = {10.1088/0004-637X/722/2/1030},
archivePrefix = {arXiv},
       eprint = {1011.0718},
 primaryClass = {astro-ph.GA},
       adsurl = {https://scixplorer.org/abs/2010ApJ...722.1030W}
}

@ARTICLE{Rawls2011,
       author = {{Rawls}, Meredith L. and {Orosz}, Jerome A. and {McClintock}, Jeffrey E. and {Torres}, Manuel A.~P. and {Bailyn}, Charles D. and {Buxton}, Michelle M.},
        title = "{Refined Neutron Star Mass Determinations for Six Eclipsing X-Ray Pulsar Binaries}",
      journal = {\apj},
         year = 2011,
        month = mar,
       volume = {730},
       number = {1},
          eid = {25},
        pages = {25},
          doi = {10.1088/0004-637X/730/1/25},
archivePrefix = {arXiv},
       eprint = {1101.2465},
 primaryClass = {astro-ph.SR},
       adsurl = {https://ui.adsabs.harvard.edu/abs/2011ApJ...730...25R}
}

@ARTICLE{Kramer2006,
       author = {{Kramer}, M. and {Stairs}, I.~H. and {Manchester}, R.~N. and {McLaughlin}, M.~A. and {Lyne}, A.~G. and {Ferdman}, R.~D. and {Burgay}, M. and {Lorimer}, D.~R. and {Possenti}, A. and {D'Amico}, N. and et al.},
        title = "{Tests of General Relativity from Timing the Double Pulsar}",
      journal = {Science},
         year = 2006,
        month = oct,
       volume = {314},
       number = {5796},
        pages = {97-102},
          doi = {10.1126/science.1132305},
archivePrefix = {arXiv},
       eprint = {astro-ph/0609417},
 primaryClass = {astro-ph},
       adsurl = {https://scixplorer.org/abs/2006Sci...314...97K}
}

@article{Popov2006,
    author = {Popov, S. B. and Turolla, R. and Possenti, A.},
    title = {{A tale of two populations: rotating radio transients and X-ray dim isolated neutron stars}},
    journal = {Monthly Notices of the Royal Astronomical Society: Letters},
    volume = {369},
    number = {1},
    pages = {L23-L26},
    year = {2006},
    month = {06},
    issn = {1745-3925},
    doi = {10.1111/j.1745-3933.2006.00166.x},
    url = {https://doi.org/10.1111/j.1745-3933.2006.00166.x},
    eprint = {https://academic.oup.com/mnrasl/article-pdf/369/1/L23/56929518/mnrasl_369_1_l23.pdf},
}

@ARTICLE{Manchester2005,
       author = {{Manchester}, R.~N. and {Hobbs}, G.~B. and {Teoh}, A. and {Hobbs}, M.},
        title = "{The Australia Telescope National Facility Pulsar Catalogue}",
      journal = {\aj},
         year = 2005,
        month = apr,
       volume = {129},
       number = {4},
        pages = {1993-2006},
          doi = {10.1086/428488},
archivePrefix = {arXiv},
       eprint = {astro-ph/0412641},
 primaryClass = {astro-ph},
       adsurl = {https://ui.adsabs.harvard.edu/abs/2005AJ....129.1993M}
}

@ARTICLE{Sweeney2022,
       author = {{Sweeney}, David and {Tuthill}, Peter and {Sharma}, Sanjib and {Hirai}, Ryosuke},
        title = "{The Galactic underworld: the spatial distribution of compact remnants}",
      journal = {\mnras},
         year = 2022,
        month = nov,
       volume = {516},
       number = {4},
        pages = {4971-4979},
          doi = {10.1093/mnras/stac2092},
archivePrefix = {arXiv},
       eprint = {2210.04241},
 primaryClass = {astro-ph.GA},
       adsurl = {https://ui.adsabs.harvard.edu/abs/2022MNRAS.516.4971S}
}

@ARTICLE{Kaczmarek2025,
       author = {{Kaczmarek}, Zofia and {McGill}, Peter and {Perkins}, Scott E. and {Dawson}, William A. and {Huston}, Macy and {Ho}, Ming-Feng and {Abrams}, Natasha S. and {Lu}, Jessica R.},
        title = "{On Finding Black Holes in Photometric Microlensing Surveys}",
      journal = {\apj},
         year = 2025,
        month = mar,
       volume = {981},
       number = {2},
          eid = {183},
        pages = {183},
          doi = {10.3847/1538-4357/adb1d7},
archivePrefix = {arXiv},
       eprint = {2410.14098},
 primaryClass = {astro-ph.SR},
       adsurl = {https://scixplorer.org/abs/2025ApJ...981..183K}
}

@ARTICLE{BelokurovEvans2002,
       author = {{Belokurov}, V.~A. and {Evans}, N.~W.},
        title = "{Astrometric microlensing with the GAIA satellite}",
      journal = {\mnras},
         year = 2002,
        month = apr,
       volume = {331},
       number = {3},
        pages = {649-665},
          doi = {10.1046/j.1365-8711.2002.05222.x},
archivePrefix = {arXiv},
       eprint = {astro-ph/0112243},
 primaryClass = {astro-ph},
       adsurl = {https://ui.adsabs.harvard.edu/abs/2002MNRAS.331..649B}
}

@ARTICLE{Rybicki2018,
       author = {{Rybicki}, Krzysztof A. and {Wyrzykowski}, {\L}ukasz and {Klencki}, Jakub and {de Bruijne}, Jos and {Belczy{\'n}ski}, Krzysztof and {Chru{\'s}li{\'n}ska}, Martyna},
        title = "{On the accuracy of mass measurement for microlensing black holes as seen by Gaia and OGLE}",
      journal = {\mnras},
         year = 2018,
        month = may,
       volume = {476},
       number = {2},
        pages = {2013-2028},
          doi = {10.1093/mnras/sty356},
archivePrefix = {arXiv},
       eprint = {1802.03258},
 primaryClass = {astro-ph.SR},
       adsurl = {https://ui.adsabs.harvard.edu/abs/2018MNRAS.476.2013R}
}

@ARTICLE{Holl2023,
       author = {{Holl}, B. and {Fabricius}, C. and {Portell}, J. and {Lindegren}, L. and {Panuzzo}, P. and {Bernet}, M. and {Casta{\~n}eda}, J. and {Jevardat de Fombelle}, G. and {Audard}, M. and {Ducourant}, C. and et al.},
        title = "{Gaia Data Release 3. Gaia scan-angle-dependent signals and spurious periods}",
      journal = {\aap},
         year = 2023,
        month = jun,
       volume = {674},
          eid = {A25},
        pages = {A25},
          doi = {10.1051/0004-6361/202245353},
archivePrefix = {arXiv},
       eprint = {2212.11971},
 primaryClass = {astro-ph.IM},
       adsurl = {https://scixplorer.org/abs/2023A&A...674A..25H}
}

@ARTICLE{Mroz2022,
       author = {{Mr{\'o}z}, Przemek and {Udalski}, Andrzej and {Gould}, Andrew},
        title = "{Systematic Errors as a Source of Mass Discrepancy in Black Hole Microlensing Event OGLE-2011-BLG-0462}",
      journal = {\apjl},
         year = 2022,
        month = oct,
       volume = {937},
       number = {2},
          eid = {L24},
        pages = {L24},
          doi = {10.3847/2041-8213/ac90bb},
archivePrefix = {arXiv},
       eprint = {2207.10729},
 primaryClass = {astro-ph.SR},
       adsurl = {https://scixplorer.org/abs/2022ApJ...937L..24M}
}

@ARTICLE{Soszynski2016,
       author = {{Soszy{\'n}ski}, I. and {Pawlak}, M. and {Pietrukowicz}, P. and {Udalski}, A. and {Szyma{\'n}ski}, M.~K. and {Wyrzykowski}, {\L}. and {Ulaczyk}, K. and {Poleski}, R. and {Koz{\l}owski}, S. and {Skowron}, D.~M. and et al.},
        title = "{The OGLE Collection of Variable Stars. Over 450 000 Eclipsing and Ellipsoidal Binary Systems Toward the Galactic Bulge}",
      journal = {\actaa},
         year = 2016,
        month = dec,
       volume = {66},
       number = {4},
        pages = {405-420},
          doi = {10.48550/arXiv.1701.03105},
archivePrefix = {arXiv},
       eprint = {1701.03105},
 primaryClass = {astro-ph.SR},
       adsurl = {https://scixplorer.org/abs/2016AcA....66..405S}
}

@ARTICLE{ZTF,
       author = {{Bellm}, Eric C. and {Kulkarni}, Shrinivas R. and {Graham}, Matthew J. and {Dekany}, Richard and {Smith}, Roger M. and {Riddle}, Reed and {Masci}, Frank J. and {Helou}, George and {Prince}, Thomas A. and {Adams}, Scott M. and et al.},
        title = "{The Zwicky Transient Facility: System Overview, Performance, and First Results}",
      journal = {\pasp},
         year = 2019,
        month = jan,
       volume = {131},
       number = {995},
        pages = {018002},
          doi = {10.1088/1538-3873/aaecbe},
archivePrefix = {arXiv},
       eprint = {1902.01932},
 primaryClass = {astro-ph.IM},
       adsurl = {https://scixplorer.org/abs/2019PASP..131a8002B}
}

@ARTICLE{Cappelluti2024,
       author = {{Cappelluti}, Nico and {Pacucci}, Fabio and {Hasinger}, G{\"u}nther},
        title = "{Constraining Wind-driven Accretion onto Gaia BH3 with Chandra}",
      journal = {\apj},
         year = 2024,
        month = oct,
       volume = {973},
       number = {2},
          eid = {75},
        pages = {75},
          doi = {10.3847/1538-4357/ad6f96},
archivePrefix = {arXiv},
       eprint = {2406.07602},
 primaryClass = {astro-ph.HE},
       adsurl = {https://scixplorer.org/abs/2024ApJ...973...75C}
}

@article{GaiaDR4lensing,
	author = {{Wyrzykowski}, {\L}. and others},
	title = "{Gaia Data Release 4: Microlensing}",
	year = 2026,
	journal = {accepted to \aap}
}

\begin{acknowledgements}
This work has made use of data from the European Space Agency (ESA) mission
{\it Gaia} (\url{https://www.cosmos.esa.int/gaia}), processed by the {\it Gaia}
Data Processing and Analysis Consortium (DPAC,
\url{https://www.cosmos.esa.int/web/gaia/dpac/consortium}). Funding for the DPAC
has been provided by national institutions, in particular the institutions
participating in the {\it Gaia} Multilateral Agreement.
\end{acknowledgements}

\appendix
\onecolumn
\section{Fit results for all 28 dark remnant lens candidates from the \gaia\ DR4 microlensing catalogue.}

\begingroup
\setlength{\tabcolsep}{4pt}
\rowcolors{2}{gray!10}{white}
\begin{table*}[!ht]
\centering
\caption{Results (medians and 16--84$^{\text{th}}$ percentiles from posterior samples) of nested sampling fits to epoch photometry and astrometry.}
\label{tab:posterior}
\renewcommand{\arraystretch}{1.4}
\rowcolors{2}{gray!10}{white}
\begin{tabular}{lccccccccc}
\hline
Lens name & DR4 source ID & $\theta_{\rm E}$ & $t_{\rm E}$ [days] & $\pi_{\rm E}$ & $M_{\rm L} [M_\odot]$ & $D_{\rm L}$ [kpc] & $v_{\rm L}$ [km/s] & $f_s$ \\
\hline
\rowcolor{white}  \textit{ Acherysia$^{\dagger}$}  & { \tiny 5968055622725412736} & $1.62_{-0.51}^{+0.49}$ & $105.4_{-2.5}^{+2.3}$ & $0.0144_{-0.0091}^{+0.0209}$ & $13.1_{-8.1}^{+23.6}$ & $9.7_{-4.8}^{+12.8}$ & $280_{-150}^{+370}$ &  \\
\rowcolor{criterionPink}  \textit{ Velysia$^{\dagger}$}  & { \tiny 4055680099471023616} & $1.57_{-0.22}^{+0.23}$ & $116.96_{-0.95}^{+0.91}$ & $0.0153_{-0.0059}^{+0.0064}$ & $12.6_{-4.0}^{+8.4}$ & $19.0_{-7.4}^{+9.4}$ & $900_{-350}^{+440}$ &  \\
\rowcolor{white}  \textit{ Anubysia$^{\dagger}$}  & { \tiny 5254312773454650880} & $3.00_{-0.29}^{+0.28}$ & $86.39_{-0.60}^{+0.62}$ & $0.043_{-0.024}^{+0.021}$ & $8.5_{-2.9}^{+10.3}$ & $5.4_{-1.6}^{+3.9}$ & $340_{-100}^{+250}$ &  \\
\rowcolor{white}  \textit{ Ereshkysia}  & { \tiny 5866151549352731648} & $0.85_{-0.45}^{+0.44}$ & $199.0_{-5.5}^{+5.8}$ & $0.018_{-0.012}^{+0.018}$ & $5.5_{-3.3}^{+9.8}$ & $14.3_{-6.8}^{+15.6}$ & $390_{-190}^{+390}$ &  \\
\rowcolor{white}  \textit{ Izanamisia$^{\star}$}  & { \tiny 4511290951726598656} & $4.68_{-0.36}^{+0.37}$ & $107.6_{-2.4}^{+2.4}$ & $0.106_{-0.013}^{+0.012}$ & $5.44_{-0.70}^{+0.82}$ & $1.51_{-0.29}^{+0.40}$ & $143_{-26}^{+35}$ &  \\
\rowcolor{white}  \textit{ Nyxia$^{\ddagger}$}  & { \tiny 5958235373313851904} & $0.91_{-0.24}^{+0.24}$ & $126.5_{-1.8}^{+1.5}$ & $0.023_{-0.014}^{+0.016}$ & $4.9_{-2.2}^{+8.0}$ & $7.2_{-2.6}^{+8.5}$ & $171_{-69}^{+218}$ &  \\
\rowcolor{white}  \textit{ Arawnisia$^{\ddagger}$}  & { \tiny 1863548552693642496} & $1.09_{-0.18}^{+0.16}$ & $78.3_{-1.7}^{+2.7}$ & $0.030_{-0.016}^{+0.013}$ & $4.3_{-1.4}^{+5.2}$ & $3.66_{-0.48}^{+0.63}$ & $51_{-18}^{+19}$ & $0.997_{-0.100}^{+0.053}$ \\
\rowcolor{white}  \textit{ Osirysia}  & { \tiny 6727552728557265536} & $0.55_{-0.34}^{+0.53}$ & $97.3_{-2.9}^{+2.9}$ & $0.023_{-0.017}^{+0.048}$ & $2.7_{-2.0}^{+8.2}$ & $12.3_{-7.0}^{+19.0}$ & $340_{-200}^{+510}$ &  \\
\rowcolor{criterionPink}  \textit{ Asphodelysia$^{\ddagger}$}  & { \tiny 4056592213195572736} & $3.23_{-0.30}^{+0.29}$ & $162.4_{-1.9}^{+1.9}$ & $0.152_{-0.018}^{+0.019}$ & $2.59_{-0.38}^{+0.45}$ & $1.88_{-0.27}^{+0.31}$ & $28.9_{-3.8}^{+3.9}$ &  \\
\rowcolor{white}  \textit{ Hadysia}  & { \tiny 5961538886031060480} & $0.52_{-0.34}^{+0.55}$ & $86.8_{-1.9}^{+1.5}$ & $0.024_{-0.018}^{+0.044}$ & $2.4_{-1.7}^{+8.9}$ & $16.0_{-8.8}^{+20.0}$ & $480_{-300}^{+690}$ &  \\
\rowcolor{criterionPink}  \textit{ Erebysia$^{\ddagger}$}  & { \tiny 5864390372320262144} & $2.89_{-0.57}^{+0.57}$ & $135.1_{-1.1}^{+1.1}$ & $0.191_{-0.012}^{+0.012}$ & $1.86_{-0.37}^{+0.39}$ & $1.64_{-0.29}^{+0.42}$ & $88.7_{-9.9}^{+11.5}$ &  \\
\rowcolor{criterionPink}  \textit{ Balorysia}  & { \tiny 4090441747947769856} & $6.05_{-0.54}^{+0.55}$ & $66.0_{-2.1}^{+2.2}$ & $0.405_{-0.056}^{+0.053}$ & $1.84_{-0.28}^{+0.36}$ & $0.309_{-0.035}^{+0.044}$ & $50.4_{-5.9}^{+7.7}$ &  \\
\hline
\rowcolor{white}  \textit{ Duatysia}  & { \tiny 6733269879761239168} & $1.55_{-0.67}^{+0.61}$ & $74.1_{-1.2}^{+1.1}$ & $0.226_{-0.024}^{+0.019}$ & $0.84_{-0.34}^{+0.32}$ & $1.89_{-0.48}^{+1.42}$ & $29_{-11}^{+24}$ &  \\
\rowcolor{white}  \textit{ Itzpapalosia}  & { \tiny 4102914637914720128} & $0.75_{-0.35}^{+0.33}$ & $122.4_{-3.4}^{+3.5}$ & $0.108_{-0.024}^{+0.025}$ & $0.83_{-0.39}^{+0.47}$ & $3.71_{-0.92}^{+1.89}$ & $69_{-18}^{+32}$ &  \\
\rowcolor{white}  \textit{ Lethysia}  & { \tiny 5877397384329104896} & $1.16_{-0.54}^{+0.51}$ & $186.6_{-2.7}^{+3.0}$ & $0.1857_{-0.0099}^{+0.0098}$ & $0.77_{-0.37}^{+0.34}$ & $3.9_{-1.1}^{+2.7}$ & $142_{-30}^{+66}$ &  \\
\rowcolor{white}  \textit{ Manalysia}  & { \tiny 1827309783335831296} & $0.61_{-0.25}^{+0.25}$ & $142.0_{-2.8}^{+2.9}$ & $0.097_{-0.012}^{+0.012}$ & $0.77_{-0.32}^{+0.34}$ & $3.47_{-0.63}^{+1.02}$ & $68_{-12}^{+19}$ &  \\
\rowcolor{criterionPink}  \textit{ Niflysia}  & { \tiny 5963748840026276224} & $1.05_{-0.23}^{+0.20}$ & $126.10_{-0.61}^{+0.65}$ & $0.1802_{-0.0056}^{+0.0056}$ & $0.72_{-0.15}^{+0.14}$ & $3.84_{-0.88}^{+1.28}$ & $52_{-16}^{+28}$ & $1.1940_{-0.0099}^{+0.0045}$ \\
\rowcolor{white}  \textit{ Navysia}  & { \tiny 4135677580466393216} & $0.256_{-0.083}^{+0.109}$ & $293.3_{-6.9}^{+8.3}$ & $0.0447_{-0.0048}^{+0.0046}$ & $0.70_{-0.23}^{+0.33}$ & $3.87_{-0.18}^{+0.21}$ & $131.0_{-6.0}^{+7.2}$ & $0.1512_{-0.0074}^{+0.0067}$ \\
\rowcolor{white}  \textit{ Donnisia}  & { \tiny 4258874624245218304} & $2.88_{-0.27}^{+0.27}$ & $103.0_{-1.1}^{+1.2}$ & $0.550_{-0.094}^{+0.071}$ & $0.644_{-0.098}^{+0.162}$ & $0.556_{-0.087}^{+0.121}$ & $17.6_{-2.9}^{+5.1}$ &  \\
\rowcolor{white}  \textit{ Oyasia}  & { \tiny 4061907492762646912} & $0.218_{-0.092}^{+0.239}$ & $154.1_{-4.0}^{+4.1}$ & $0.048_{-0.019}^{+0.021}$ & $0.60_{-0.30}^{+0.83}$ & $8.6_{-4.6}^{+16.0}$ & $320_{-170}^{+580}$ &  \\
\rowcolor{white}  \textit{ Yamisia}  & { \tiny 4048864055145726976} & $1.04_{-0.51}^{+0.49}$ & $69.2_{-2.4}^{+2.4}$ & $0.215_{-0.037}^{+0.036}$ & $0.59_{-0.30}^{+0.34}$ & $3.9_{-1.3}^{+3.0}$ & $215_{-51}^{+98}$ &  \\
\rowcolor{criterionPink}  \textit{ Moirysia}  & { \tiny 4041207399653837312} & $1.34_{-0.17}^{+0.17}$ & $101.7_{-1.4}^{+1.4}$ & $0.336_{-0.031}^{+0.040}$ & $0.489_{-0.084}^{+0.087}$ & $1.58_{-0.20}^{+0.25}$ & $75.5_{-6.7}^{+8.5}$ &  \\
\rowcolor{white}  \textit{ Thanatysia}  & { \tiny 449125318559730176} & $1.37_{-0.56}^{+0.58}$ & $132.5_{-1.4}^{+1.5}$ & $0.367_{-0.013}^{+0.010}$ & $0.46_{-0.19}^{+0.20}$ & $1.44_{-0.42}^{+0.90}$ & $29.1_{-4.4}^{+6.3}$ &  \\
\rowcolor{criterionPink}  \textit{ Tartarysia}  & { \tiny 4117363771228134400} & $0.42_{-0.23}^{+0.25}$ & $61.3_{-1.8}^{+1.6}$ & $0.328_{-0.062}^{+0.071}$ & $0.156_{-0.087}^{+0.116}$ & $5.9_{-2.1}^{+4.7}$ & $123_{-28}^{+59}$ &  \\
\rowcolor{white}  \textit{ Camazosia}  & { \tiny 4257792468608166656} & $0.34_{-0.15}^{+0.16}$ & $57.6_{-1.2}^{+1.1}$ & $0.336_{-0.022}^{+0.022}$ & $0.126_{-0.055}^{+0.061}$ & $3.21_{-0.49}^{+0.62}$ & $101_{-10}^{+14}$ &  \\
\rowcolor{criterionPink}  \textit{ Hecatysia}  & { \tiny 4089281071809783424} & $0.79_{-0.35}^{+2.06}$ & $70.6_{-3.2}^{+3.0}$ & $0.80_{-0.15}^{+0.14}$ & $0.121_{-0.054}^{+0.325}$ & $1.39_{-0.98}^{+1.06}$ & $51_{-16}^{+36}$ &  \\
\rowcolor{white}  \textit{ Tuonysia}  & { \tiny 4274948109837878528} & $0.205_{-0.081}^{+0.222}$ & $114.2_{-5.9}^{+5.8}$ & $0.34_{-0.12}^{+0.11}$ & $0.075_{-0.033}^{+0.109}$ & $3.5_{-1.3}^{+4.2}$ & $116_{-42}^{+138}$ &  \\
\rowcolor{white}  \textit{ Kalmysia}  & { \tiny 5864043300204348416} & $0.220_{-0.060}^{+0.065}$ & $58.40_{-0.32}^{+0.34}$ & $0.4870_{-0.0048}^{+0.0042}$ & $0.056_{-0.015}^{+0.016}$ & $4.99_{-0.83}^{+1.14}$ & $129_{-19}^{+27}$ & $1.1914_{-0.0126}^{+0.0064}$ \\
\hline
\end{tabular}
\tablefoot{Sorted by descending $M_L$. `Lens name' is reported as in \href{https://gea.esac.esa.int/archive/documentation/GDR4/Data_analysis/chap_cu7var/sec_cu7var_ml/}{Gaia DR4 Documentation: Microlensing} and accompanied by the \gaia\ DR4 source IDs for the source star. $f_s$ is reported only where a fit with relaxed $f_s$ is preferred. Events highlighted in pink trigger astrometric quality flags (Table~\ref{tab:flags}).
The symbols $\star$, $\dagger$, and $\ddagger$ denote belonging to golden, silver, and bronze samples of dark remnant candidates in this study. Events above the horizontal line ($M_{\rm L} = 1 M_\odot$) are considered for selection for these samples. See Section~\ref{sec:candidates} for discussion of individual cases.}
\end{table*}

\end{document}